\documentclass[a4paper,11pt]{article}
\usepackage{jheppub} 
\usepackage{amsmath}
\usepackage{tikz-cd}
\usepackage{lineno}
\usepackage{booktabs}
\usepackage{tabularx}

\title{\boldmath Screening Integrals and the Irregular BPZ-KZ Correspondence in Type $A_{n-1}$}

\author{George Y. Liu}

\emailAdd{gliuhepth@gmail.com}

\abstract{We study the $A_{n-1}$ irregular rank $r$ BPZ-KZ correspondence through Gauss-Manin system of screeing integrals with one screening per simple root. On one side, we derive a $W_n$ BPZ equation using the quantum Miura transformation. Then we show that the Gauss-Manin periods span a subspace of the solution space to the BPZ equation. From the other side we identify the formal confluent limit of the normalized dual KZ module modulo its kernel with the GM module over a certain field algebraic extension $\mathbb{K}^{\prime}$. This induces an isomorphism of the local solution spaces and relates the KZ solution spaces to the BPZ solution spaces for general $n,r$. Also, we prove a weaker version of the BPZ-KZ correspondence for the multi-screening sector. We then recover the screening integrand from $3$d $\mathcal{N}=2$ holomorphic blocks. The irregular puncture data identify $D_{nr}SU(n)$ as the common four-dimensional bulk for the BPZ and confluent KZ descriptions. In the $D_6(SU(3))$ example, we interpret this change of basis as a candidate surface-defect transition in the sector with one screening per simple root, and give supporting evidence at the level of the three-dimensional vortex theory.}

\begin{document}
\maketitle
\flushbottom

\section{Introduction}

The relation between the Knizhnik--Zamolodchikov (KZ)  equations and the Belavin--Polyakov--Zamolodchikov (BPZ) equations provides a connection between two-dimensional 
conformal field theories with affine Lie algebra symmetry and those with Virasoro or, more generally, $W_n$ algebra symmetry. The regular case correspondence 
for $\widehat{\mathfrak{sl}}_2$ has been studied in \cite{Ribault:2005wp}. On the other hand, Schechtman and Varchenko construct an integral representation of KZ solutions  \cite{SchechtmanVarchenko} that relates the KZ connection to the Gauss--Manin connection of a certain family of hypergeometric integrals.

The study of conformal blocks with irregular singularities is closely related to the AGT correspondence \cite{Alday_2010,Wyllard:2009hg} and quantum integrable systems. Indeed, irregular conformal blocks can be obtained through the collision of regular vertex operators and, in the framework of the generalized AGT correspondence, are related to the partition functions of four-dimensional $\mathcal{N}=2$ supersymmetric gauge theories with irregular punctures \cite{Gaiotto:2009ma,Gaiotto_2012}. On the KZ side, the corresponding confluent equations and their integral representations have been studied in \cite{Nagoya_2010,Nagoya_2011}.

The direct motivation of this paper comes from a series of recent works of Haghighat and his collaborators. In \cite{Haghighat:2023vzu}, the authors studied 
Liouville conformal blocks with irregular insertions, derived the corresponding BPZ equations and constructed their integral representations. The relation between 
these irregular conformal blocks and the KZ equations was further studied in 
\cite{Gukov:2024yxa}, where the authors constructed irregular representations of the affine Lie algebra $\widehat{\mathfrak{sl}}_2$. More recently, 
the irregular KZ--BPZ correspondence has been studied from the perspective of the quantization of flat connections associated with Argyres--Douglas theories 
\cite{banerjee2026quantumflatconnectionskz}. In \cite{banerjee2026quantumlanglandscorrespondencepainleve}, the authors further studied the correspondence in the case of quantum Painlev\'e II through the Drinfeld--Sokolov reduction of an irregular affine module. Recently, Sun \cite{sun2026irregularmodulesquantumisomonodromy} constructed a Wakimoto realization of universal irregular affine modules and established the compatibility of the irregular KZ connection with the quantum isomonodromy connection. For $\mathfrak{sl}_2$, he further established an irregular KZ--BPZ correspondence in the presence of multiple irregular and spin-$1/2$ insertions, with additional BPZ equations associated with the simple zeros of the Whittaker differential.

A natural question is whether one can generalize these constructions from $\mathfrak{sl}_2$ to $\mathfrak{sl}_n$ and the corresponding $A_{n-1}$ Toda 
theory. However, the generalization is not straightforward. Indeed, on the BPZ side, unlike in Liouville theory, the Ward identities of the $\mathcal{W}_n$ algebra do not in general determine all the descendant correlation functions in terms of the original correlation function. As a result, the insertion of a completely degenerate field does not necessarily give rise to a closed differential equation. While on the integral side, the presence of different species of screening operators and their interactions makes the structure of the differential relations more complicated.

In this paper, building upon the above-mentioned works, we study the irregular BPZ--KZ correspondence for $\mathfrak{sl}_n$ with general $n$ and irregular rank $r$.
More precisely, we consider irregular Toda conformal blocks with a fundamental degenerate insertion and one screening operator for each simple root. Rather than
directly constructing irregular representations of $\widehat{\mathfrak{sl}}_n$, we take a different approach based on the Gauss--Manin connection associated with
the screening integrals. The multi-screening case is also studied, but under the condition $r \geq \max_a  N_a$, here $N_a$ denotes the number of screenings of the $a$th root. 

On the BPZ side, we use the factorization of the quantum Miura transformation to construct the irregular BPZ operator for general $n$ and $r$. For the one-screening-per-simple-root sector, we then study the twisted de Rham cohomology associated with the screening integrals. By constructing a basis of logarithmic vector fields and applying the twisted logarithmic comparison theorem of Bath and Saito \cite{bath2024twistedlogarithmiccomplexespositively}, we obtain, under suitable non-resonance conditions, an isomorphism of differential modules
\begin{equation}
    L/\mathcal{I} \simeq M_{\mathrm{GM}},
\end{equation}
where $\mathcal{I}$ is the left ideal generated by a finite set of differential relations, including the integration-by-parts relations. In particular, these
relations exhaust the differential relations of the distinguished cohomology class, and the irregular BPZ operator belongs to the same left ideal. We also discuss the multi-screening case at the end of this section. 

On the KZ side, we start from the Schechtman--Varchenko integral representations of the regular $\mathfrak{sl}_n$ KZ equations and construct an explicit collision
procedure. We show that the corresponding cohomological map intertwines the scalar-normalized dual KZ connection with the Gauss--Manin connection. Furthermore, we prove
that the map is surjective in the formal collision setting and that the confluent limit of an appropriate quotient of the dual KZ module recovers the same Gauss--Manin differential module. We also give an explicit description of this kernel. In this sense, the Gauss--Manin system provides a common mathematical object underlying the irregular BPZ and KZ constructions. As a result, the Stokes local system on both sides should be compatible. 

Finally, we discuss the physical meaning of the above correspondence in the framework of the AGT correspondence and the gauge/vortex triality
\cite{Aganagic:2014oia}. We relate the confluent screening integrals to three-dimensional holomorphic blocks and consider the four-dimensional $D_6(SU(3))$
theory with a fundamental surface defect as an example. More generally, the corresponding $4$d bulk theory for $n,r$ is the $4$d $D_{nr}(SU(n))$ theory. Motivated by the surface-defect transition studied by Jeong and Lee \cite{JeongLee2024} in the regular case, we further propose a physical interpretation of our cohomological correspondence as a confluent version of such a transition.

This paper is organized as follows. In Section 2, we review the basic properties of Toda theory and the physical meaning of screening operators and degenerate
fields. In Section 3, we derive the irregular BPZ equation and study the associated Gauss--Manin system. In Section 4, we construct the correspondence from
the KZ side. In Section 5, we discuss the physical interpretation of our construction. Several technical identities are proved in Appendix A. In appendix B, we explicitly compute nine-dimensional period matrix. 

\section{The Toda theory}

In this section we briefly review the basic properties of Toda theory. Toda field theories are the generalization of Liouville field theory. Indeed, the Liouville action is given by
\begin{equation}
    S_L[\varphi] = \frac{1}{4\pi} \int_{\Sigma} d^2x \sqrt{g} [(\nabla \varphi)^2+QR\varphi+4\pi \mu e^{2b \varphi}].
\end{equation}
In Toda theory, a simple lie algebra $\mathfrak{g}$ is introduced and the scalar fields take values in the Cartan sub-algebra, i.e. $\varphi(x) \in \mathfrak{h}_{\mathbb{R}}$. If $\text{rank}\,\mathfrak{g} = l$, then there are $l$ scalar fields in the theory. Denote the simple roots by $\alpha_1, \dots, \alpha _l$, then for a simple-laced Lie algebra, Toda action can be written as
\begin{equation}
    S_T[\phi] =\frac{1}{8\pi} \int_{\Sigma} d^2x \sqrt{g} \left[ (\nabla \varphi, \nabla \varphi) +2R(Q,\varphi) +8\pi \sum_{a=1}^l \mu_a e^{(\alpha_a, \varphi)}  \right].  
\end{equation}
The background charge is $Q= (b+b^{-1})\rho$ and $\rho =  \frac{1}{2}\sum_{\beta \in \Delta_+} \beta$ is the Weyl vector. The screening vertex operators correspond directly to the interaction part of $S_T$, namely
\begin{equation}
    S_{\rm int} = \sum_{a=1}^{n-1} \mu_a \int_{\Sigma} d^2x \sqrt{g} V_{b\alpha_a}, \label{eq: screening op}
\end{equation}
here $V_{\alpha}(z,\bar{z}) = :e^{(\alpha, \phi(z,\bar{z}))}:$. Indeed, write $S_T=S_0+S_{\rm int}$, then we consider the correlation function expansion
\begin{equation}
\begin{aligned}
    G&= \int \mathcal{D}[\varphi] e^{-S_T[\varphi]} \prod_{i} V_{\alpha_i}(z_i)\\
    &= \int \mathcal{D}[\varphi] e^{-S_0[\varphi]} e^{-S_{\rm int}[\varphi]} \prod_{i} V_{\alpha_i}(z_i) \\
    &= \int \mathcal{D}[\varphi] e^{-S_0[\varphi]}\prod_i V_{\alpha_i}(z_i) \prod_{a=1}^{n-1} \sum_{N_a=0} \frac{(-\mu_a)^{N_a}}{N_a!} \left( \int_{\Sigma} V_{b\alpha_a}(x) d^2x   \right)^{N_a} \\
    &= \sum_{N_1,\dots,N_{n-1} \geq 0 } \prod_{a=1}^{n-1}\frac{(-\mu_a)^{N_a}}{N_a!} \int\prod_{a=1}^{n-1} \prod_{j=1}^{N_a}  d^2x_{a,j}  \left\langle \prod_i V_{\alpha_i}(z_i) \prod_{a=1}^{n-1}\prod_{j=1}^{N_a} V_{b\alpha_a}(x_{a,j}) \right\rangle_0 . 
\end{aligned}
\end{equation}

The conformal dimension of a general vertex operator $V_{\alpha}(z,\bar{z})$ is $\Delta(\alpha)= \frac{1}{2} (\alpha,2Q-\alpha)$. Using $(\rho, \alpha_a)= 1, (\alpha_a, \alpha_a)=2$, we have $\Delta(b\alpha_a)= b(b+b^{-1})-b^2=1$. This guarantees that the integral of $V_{b\alpha_a}$ is compatible with the Virasoro symmetry. 

For $A_{n-1}$ Toda theory($\mathfrak{sl}_n$), the Cartan subalgebra is
\begin{equation}
    \mathfrak{h}_{\mathbb{R}} = \left\{ (q_1, q_2, \dots, q_n) \in \mathbb{R}^n| \sum_{i=1}^n q_i =0  \right\},
\end{equation}
and the simple roots are $\alpha_a = e_a- e_{a+1}, \, a=1,\dots, n-1$. 

In the free field representation, we take the normalization $\phi^a (z)\phi^b(w) \sim -\delta^{ab} \log (z-w)$. In the free field representation the energy momentum tensor of Toda theory is
\begin{equation}
    T(z) = -\frac{1}{2}:(\partial\phi, \partial\phi): +(Q,\partial^2 \phi). 
\end{equation}

Toda theory possesses the $W_n$ algebra symmetry. The primary chiral conserved currents of Liouville theory are $T(z)$ satisfying $\bar{\partial}T(z) =0$. Likewise, the $A_{n-1}$ Toda theory has a set of chiral conserved currents $W^{(2)}(z), W^{(3)}(z), \dots, W^{(n)}(z)$ satisfying $\bar{\partial} W^{(k)}(z) =0$ and $W^{(2)}(z) = T(z)$. Each $W^{(k)}$ has conformal spin $k$ and has the expansion
\begin{equation}
    W^{(k)}(z) = \sum_{m\in \mathbb{Z}} \frac{W^{(k)}_m}{z^{m+k}}. 
\end{equation}
The OPE relations are
\begin{equation}
T(z)W^{(k)}(w) \sim\frac{kW^{(k)}(w)}{(z-w)^2}+ \frac{\partial W^{(k)}(w)}{z-w}.
\end{equation}
Hence $[L_m,W^{(k)}_p]= ((k-1)m-p)W_{m+p}^{(k)}$. 

Finally we review the Miura transformation \cite{Bouwknegt_1993,Fateev:1987zh}. Let $h_i:=e_i-\frac{1}{n}\sum_{j=1}^n e_j$ be the weight of the fundamental representation of $\mathfrak{sl}_n$. These $h_i$s satisfy $(h_i,h_j)= \delta_{ij}-1/n$ and $\sum_{i=1}^n h_i=0$. Also $\alpha_a =h_a-h_{a+1}$. The Cartan/Heisenberg currents are given by 
\begin{equation}
    J_i(z)= (h_i, \partial\phi(z)).
\end{equation}
Then $\sum J_i(z)=0$. Let $D=(b+b^{-1}) \partial_z$, the quantum Miura operator is
\begin{equation}
    \mathcal{M}_n =:(D+J_n)(D+J_{n-1})\dots (D+J_1): = D^n+ \sum_{k=2}^n U_k(z)D^{n-k} ,
\end{equation}
here $U_k$s are polynomials consisting of $J_i$ and their differentials. Furthermore, these $U_i$s generate the $W_n$ algebra. 

By looking closely to (\ref{eq: screening op}), there is a corresponding screening current $S_a=:e^{b(\alpha_a,\phi(z))}:$ for each simple root $\alpha_a$. We write $\text{Q}_a= \int_{\Gamma} dz S_a(z)$. The most important property is that \cite[Eq.~(6.44)-(6.47)]{Bouwknegt_1993}
\begin{equation}
    [W^{(k)}_m, \text{Q}_a] = 0. 
\end{equation}

\subsection{Degenerate fields and fusion rules}
In Toda theory, there are two types of degenerate fields: completely degenerate fields and semi-degenerate fields. Similar to the Liouville case, the Kac determinant condition says that the degenerate condition is that there exists a positive root $\alpha$ and positive integers $p,q$ such that
\begin{equation}
    (\lambda-\text{Q},\alpha) = \pm  (pb+\frac{q}{b}).
\end{equation}
This condition corresponds to Kac determinant zero points at level $pq$. The completely degenerate fields have the form
\begin{equation}
    \lambda_{\rm degenerate} = -b\Lambda_+-\frac{1}{b}\Lambda_-,
\end{equation}
here $\Lambda_+, \Lambda_-$ are dominant integral weights, i.e. $\Lambda_{+} = \sum_{a=1}^{n-1} m_a \omega_a,\,\lambda_-=\sum_{a=1}^{n-1} n_a \omega_a$, $m_a,n_a \in \mathbb{Z}_{\geq 0}$. One may check directly that
\begin{equation}
    (\lambda_{\rm degenerate}- \text{Q}, \alpha_a ) = -(m_a+1)b-\frac{n_a+1}{b}. 
\end{equation}
Therefore it is clear that such weights are completely degenerate because the degeneration happens along all directions of simple roots. A semi-degenerate field, by contrast, satisfies the degeneracy condition only along a subset of the simple root directions. For example, one may take $\lambda_{\rm semi} = \nu\omega_{n-1}$, here $\nu$ is a continuous parameter. For $a=1,\dots, n-2$, we have $(\lambda_{\rm semi},\alpha_a)=0$, so $(\lambda_{\rm semi}-\text{Q},\alpha_a)= -b-b^{-1}$. However, for the last simple root $\alpha_{n-1}$, $(\lambda_{\rm semi}-\text{Q}, \alpha_{n-1})=\nu -(b+b^{-1})$. 

The generic fusion rule is
\begin{equation}
    [V_{-b\Lambda_+-b^{-1}\Lambda_-}] \boxtimes  [V_{\lambda}]= \bigoplus_{h\in \text{Wt}(R_{\Lambda_+}), \tilde{h} \in \text{Wt}(R_{\Lambda_-})} [V_{\lambda-bh-b^{-1}\tilde{h}}].
\end{equation}
Specifically, if $\Lambda_+=\omega_1$, $\Lambda_-=0$, then the finite representation is $R_{\omega_1}=\mathbb{C}^n$ with the weights $h_1,h_2,\dots , h_n$. Hence 
\begin{equation}
    [V_{-b\omega_1}] \boxtimes [V_{\lambda}] = \bigoplus_{i=1}^n [V_{\lambda-bh_i}]. \label{eq: fusionRules}
\end{equation}

Unlike Liouville theory, Toda theory cannot determine the BPZ equations solely from fully degenerate fields. In Liouville theory, we have the Virasoro Ward Identity
\begin{equation}
    \left\langle T(\xi) \prod_{i=1}^NV_{\lambda_i}(z_i)  \right\rangle = \sum_i \left[ \frac{\Delta_i}{(\xi-z_i)^2}+\frac{1}{\xi-z_i}\partial_{z_i}\right]\left\langle  \prod_{i=1}^NV_{\lambda_i}(z_i)  \right\rangle.
\end{equation}
Therefore, all singular coefficients arising from the insertion of $T(\xi)$ are determined by $G:=\left\langle\prod_{i=1}^NV_{\lambda_i}(z_i) \right\rangle$ and its coordinate derivatives, and the Virasoro descendant correlation functions can be turned recursively to differential operators of the original correlation function. As a result, one can derive the closed BPZ equation through inserting $V_{-b/2}$. However, this does not work for $W_n$ algebra. We take $W_3$ as an example:
\begin{equation}
    \left\langle W(\xi) \prod_{i=1}^NV_{\lambda_i}(z_i) \right\rangle = \sum_i \left[ \frac{w_iG}{(\xi-z_i)^3}+\frac{A_i}{(\xi-z_i)^2}+\frac{B_i}{\xi-z_i} \right],
\end{equation}
here $A_i =\langle (W_{-1}V_{\lambda_i})(z_i) \prod_{j\neq i} V_{\lambda_j}(z_j) \rangle$, $B_i=\langle (W_{-2}V_{\lambda_i})(z_i) \prod_{j\neq i} V_{\lambda_j}(z_j) \rangle$. For generic primary, $A_i$ and $B_i$ are both unknown correlation function. Take $N=4$ and place $4$ vertices at finite positions. For $W_3$ there are totally $8$ unknown descendant correlators. Since the conformal spin of $W_3$ is $3$, at infinity
\begin{equation}
    \left\langle W(\xi) \prod_i V_i(z_i) \right\rangle = O(\xi^{-6}). 
\end{equation}
Expanding respect to $\xi$, we obtain $5$ global Ward Identities
\begin{equation}
    \sum_i \left[ z_i^m B_i+mz_i^{m-1}A_i+\binom m2 z_i^{m-2}w_iG \right]=0,\,\,\,m=0,1,2,3,4. 
\end{equation}
Now we have $8$ unknown variables and $5$ Ward Identities, which implies that three variables are not determined. If $V_1=V_{-b\omega_1}$, then the level-one and level-two null relations would determine two more variables. Now there is only one variable left. Here the semi-degenerate fields come in. Indeed, if we let $V_2= V_{\nu \omega_2}$, then the semi-degenerate insertion provides the last desired relation. 

However, in this paper we will not insert the semi-degenerate field. Instead, by utilizing the irregular times, we can turn the null relations to scalar PDEs as we will show in section~3.  

\subsection{The AGT correspondence and the Gauge/Vortex triality}

For $A_{n-1}$ Toda theory, there are three kinds of vectors that we frequently use, and the vertex operators along these vectors admit different physical explanations. 
\begin{table}[htbp]
    \centering
    \small
    \setlength{\tabcolsep}{5pt}
    \renewcommand{\arraystretch}{1.2}
    \begin{tabular}{lll}
        \toprule
        Lie algebra & CFT & Gauge theory \\
        \midrule
        Simple roots $\alpha_a$
        & Screening species
        & Vortex quiver nodes \\
        Fundamental weights $\omega_a$
        & Degenerate fields
        & Defect representations \\
        Defining weights $h_i$
        & Fusion channels
        & Defect vacua / spectral sheets \\
        \bottomrule
    \end{tabular}
    \caption{Lie algebraic dictionary.}
    \label{tab:dictionary}
\end{table}

Basically, in the AGT correspondence dictionary, the fundamental weights determine the type of defects, the weights of the representation determine the defect branches, while the simple root screenings realize momentum transfer between different sheets. Specifically, the insertion of the completely degenerate field $V_{-b\omega_1}$ corresponds to a fundamental surface defect in the $4$d bulk theory \cite{Gomis_2016}. Recall the fusion rules (\ref{eq: fusionRules}), and that $h_1=\omega_1, h_2=h_1-\alpha_1$, $h_k=h_{k-1}-\alpha_{k-1}$. As a result, 
\begin{equation}
    \lambda-b \omega_1+b\sum_{a=1}^{i-1} \alpha_a = \lambda -bh_i,
\end{equation}
which implies that the simple root screenings realize the weight chain of the fundamental representation. In the AGT dictionary, the weights of fundamental representation label the vacuum \cite{Gomis_2016,Longhi_2016}. 

However, the AGT dictionary does not explain the integral variables/insertion positions $x_1,\dots, x_n$. This question is answered by Aganagic-Haouzi-Shakirov in \cite{Aganagic:2014oia}, in which they explain the correspondence between screening numbers and Vortex gauge groups. For a general Toda block
\begin{equation}
    \mathcal{F} = \left\langle \prod_i V_{\lambda_i}(z_i) \prod_{a=1}^{n-1} \text{Q}_a^{N_a}\right\rangle,
\end{equation}
in AHS's triality, the corresponding vortex gauge theory possess the the gauge group $G_{\text{vortex }}= \prod_{a=1}^{n-1} U(N_a)$. More precisely, a simple root $\alpha_a$ corresponds to a quiver node $a$ and the insertion position $x_{a,I}$ corresponds to the Coulomb/localization variables.

\section{The Gauss Manin Periods}

In this section we show the relation between a certain Gauss-Manin system and the $W_n$ Toda BPZ equation. We first define 
\begin{equation}
    \Phi(\mathbf{x};z,c) = \prod_{a=1}^l x_a^{a_a}(x_1-z)^{\beta} \prod_{a=1}^{l-1}(x_a-x_{a+1})^{\beta} \exp \left( \sum_{a=1}^l \sum_{m=1}^r  \frac{c_m^{(a)}}{mx_a^m} \right) \label{eq: mfunction}
\end{equation}
and $\Psi (z, \mathbf{c}) = \int_{\Gamma} d^lx \, \Phi$.  In fact, if we consider the correlation function
\begin{equation}
    \left\langle V_{\alpha_{\infty}}(\infty)V_{-b\omega_1}(z) \prod^l_{a=1}V_{b\alpha_a}(x_a)I_{\lambda}^{(r)}(0)\right\rangle = K(z,c)\widetilde{\Phi}(x;z,c), \label{eq: corrl}
\end{equation}
here
\begin{equation}
    I_{\lambda}^{(r)}(0):= \exp \left[ (\lambda_0,\varphi(0))+\sum_{m=1}^r\frac{(\lambda_m,\partial^m\varphi(0))}{m!}\right], \,\, V_{\alpha}(x)=:e^{(\alpha,\varphi(x))}:. 
\end{equation} 
Indeed, we take the simple root $\alpha_a=e_a-e_{a+1}$, the fundamental weight $\omega_a= \sum_{i=1}^a e_i -\frac{a}{n}\sum_{i=1}^n e_i$ and therefore $(\alpha_a, \omega_b)= \delta_{ab}$, $(\omega_a)_1=\frac{n-a}{n}$. We then choose $\lambda_0=-\frac{1}{b}\sum_{a=1}^la_a\omega_a$, $\lambda_m=\frac{1}{b}\sum_{a=1}^lc_m^{(a)}\omega_a, \,1\leq m\leq r$. Since the OPE of free bosons is $\langle \varphi(z_1)\varphi(z_2) \rangle=-\log (z_1-z_2)$, $\langle\varphi(z)\partial^m\varphi(0)\rangle= \frac{(m-1)!}{x^m}$. Therefore
\begin{equation}
   V_{b\alpha_a}(x_a) I_{\lambda}^{(r)}(0)= x_a^{a_a}\exp\left(  \sum_{m=1}^r \frac{c_m^{(a)}}{mx_a^m}\right): V_{b\alpha_a}(x_a)I_{\lambda}^{(r)}(0):. 
\end{equation}
On the other hand, the contraction of screenings is $V_{b\alpha_{i}}(x_i)V_{b\alpha_j}(x_j) = (x_i-x_j)^{-b^2(\alpha_i,\alpha_j)}:V_{b\alpha_{i}}(x_i)V_{b\alpha_j}(x_j):$. The ajacent simple roots satisfy $(\alpha_a,\alpha_{a+1})=-1$, therefore $(x_{a}-x_{a+1})^{-b^2(\alpha_{a},\alpha_{a+1})}=(x_a-x_{a+1})^{\beta}$. Similarly, the contraction of $V_{-b\omega_q}(z)$ and $V_{b\alpha_a}(x_a)$ will give $(x_1-z)^{\beta}$. Therefore we conclude that the  correlation function (\ref{eq: corrl}) do reproduce $\Phi$, i.e. $\widetilde{\Phi}=\Phi$. Moreover, the exponential part corresponds to the Gaiotto irregular states.  

The Cartan currents are given by $\mathbf{J}= \partial \mathbf{\varphi}$. Then
\begin{equation}
    \mathbf{J}(z)I_{\lambda}^{(r)}(0) \sim -\left( \frac{\lambda_0}{z}+\frac{\lambda_1}{z^2} \dots +\frac{\lambda_r}{z^{r+1}} \right)I_{\lambda}^{(r)}(0). \label{eq: JIOPE}
\end{equation}
If we write $|I_r\rangle = I_{\lambda}^{(r)}|0\rangle$, and $\mathbf{J}(z)= \sum_{k\in \mathbb{Z}} \mathbf{J}_k z^{-k-1}$, then
\begin{equation}
    \mathbf{J}_k |I_r \rangle = -\lambda_k |I_r\rangle , \,1\leq k \leq r,
\end{equation}
and $\mathbf{J}_k |I_r\rangle =0$ for $k>r$.  It remains to check the Virasoro modes. The Toda stress tensor is
\begin{equation}
    T(z)= -\frac{1}{2} :(\mathbf{J}(z),\mathbf{J}(z)):+ (\mathbf{Q},\partial\mathbf{J}(z)),
\end{equation}
here $\mathbf{Q}=(b+b^{-1})\mathbf{\rho}$ and $\rho$ is the Weyl vector. Define $\mathbf{A}:=\sum_{m=0}^r \lambda/z^{m+1}$. According to (\ref{eq: JIOPE}), the contraction of the currents and the irregular vertex is $-\mathbf{A}(z)$. Applying Wick's theorem to $T(z)I_{\lambda}^{(r)}(0)$, double contraction of the first term gives $-\frac{1}{2}(\mathbf{A}(z), \mathbf{A}(z))I_{\lambda}^{(r)}(0)$ and $(\mathbf{Q},\partial \mathbf{J}(z))I_{\lambda}^{(r)} \sim (\mathbf{Q,\partial\mathbf{J}}(z))I_{\lambda}^{(r)}$, therefore, the total singular part is
\begin{equation}
\begin{aligned}
    T(z)I_{\lambda}^{(r)}(0) &\sim  \left[  -\frac{1}{2}(\mathbf{A}(z),\mathbf{A}(z))-(\mathbf{Q}, \partial \mathbf{A}(z))\right]I_{\lambda}^{(0)} +(\mathbf{A}(z),:\mathbf{J}(z)I_{\lambda}^{(r)}: )\\
    &= \left[ -\frac{1}{2} \sum_{i,j=0}^r\frac{(\lambda_i,\lambda_j)}{z^{i+j+2}}+\sum_{m=0}^r \frac{(m+1)(\mathbf{Q}, \lambda_m)}{z^{m+2}}\right] I_{\lambda}^{(r)}+O\left(\frac{1}{z^{r+1}} \right).  
    \end{aligned}
\end{equation}
If we expand $T(z)$ in the Virasoro modes, namely $T(z) =\sum_{k \in \mathbb{Z}} L_{k}z^{-k-2}$, then 
\begin{equation}
    \Lambda_k = -\frac{1}{2} \sum_{i+j=k, 0\leq i,j \leq r} (\lambda_i,\lambda_j) +(k+1) (\mathbf{Q}, \lambda_k), \,r\leq k \leq 2r. 
\end{equation}
We also adopt the convention that $\lambda_k=0$ for $k>r$. Then $L_k|I_r\rangle=0$ for $k>2r$. Therefore what we obtianed is precisely the Gaiotto irregular states. 

\subsection{BPZ equation for general n}

Rather than what we introduced before, we now take a different approach to the BPZ equation. We use the factorization of the quantum Miura transformation to construct an annihilation operator, and then deal with the screening poles and the irregular Ward Identities. The advantage of this approach is that the quantum Miura transformation allows us to realize the $W_n$ generators as normally ordered differential polynomials in Heisenberg currents. The coherent-state realization of the irregular state, together with the assumption of one screening insertion for each simple root, enables us to express the relevant contributions to the Ward identities in terms of derivatives with respect to the irregular times. Consequently, the $W_n$ null-vector relations, which in general do not yield a closed differential equation, can be reduced to a scalar PDE in the insertion coordinate and the irregular times. The case of multiple screening insertions will be discussed in Section 3.4.

In this section, we rescale the Cartan current by $\mathbf{J}(\xi) = b \partial \varphi(\xi)$ and choose the parameters $q_0=\beta+1$, $\beta=b^2$. Then the OPE (\ref{eq: JIOPE}) becomes $\mathbf{J}(\xi)I_\lambda^{(r)}(0)\sim -b\left( \frac{\lambda_0}{\xi}
+\sum_{m=1}^r\frac{\lambda_m}{\xi^{m+1}} \right)I_\lambda^{(r)}(0)$. We take $\mathbf V(\xi)$ as the singular current profile induced by the irregular vertex at the origin, i.e after plugging the value of $\lambda_i$, 
\begin{equation}
     \mathbf{V}(\xi)= \frac{\sum_a  a_a\omega_a}{\xi}- \sum_{a,m} \frac{c^{(a)}_m \omega_a}{\xi^{m+1}}.
\end{equation}
We consider the expression $V_{-b\omega_1}(z)I_\lambda^{(r)}(0)$. From the Wick contraction of free Boson, $V_{-b\omega_1}(z)I_\lambda^{(r)}(0)=K(z,\mathbf c)
:V_{-b\omega_1}(z)I_\lambda^{(r)}(0):$. Therefore
\begin{equation}
    K=z^{-\sum_a (n-a)a_a/n} \exp \left[ -\sum_{a,m}\frac{(n-a)c_m^{(a)}}{nmz^m} \right].  \label{eq: Kexpression}
\end{equation}
The interesting property is that $\partial_z \log K = b(\omega_1, \sum_{m=0}^r\lambda_m/z^{m+1}) = -(\omega_1,\mathbf{V}(z))$. Since $\mathbf{V}$ is a vector in the Cartan subalgebra of $\mathfrak{sl}_n$, $\sum_{i=1}^n V_i =0 $. Hence the free field factor $K$ satisfies $-\partial_z \log K=V_1(z)=\sum_a\frac{(n-a)a_a}{nz}-\sum_{a,m}\frac{(n-a)c_m^{(a)}}{nz^{m+1}}$.

Since $\Phi$ collects all the contraction factors involving the screening vertices, while $K$ accounts for the contraction between the degenerate and irregular vertices,
the full unintegrated free-field correlator is given by
\begin{equation}
    \mathcal{F}(\mathbf{x};z,\mathbf{c}) = K(z,\mathbf{c})\Phi(\mathbf{x};z,\mathbf{c}).
    \label{eq: correlator}
\end{equation}
As $K$ is independent of the screening variables, the corresponding screened conformal block is
\begin{equation}
    \mathcal{B}_{\Gamma}(z,\mathbf{c}) = \int_{\Gamma} d^l x\,\mathcal{F}
    = K(z,\mathbf{c})\Psi(z,\mathbf{c}).
\end{equation}
Throughout this section, we assume that $\Gamma$ is a horizontal twisted cycle (or an appropriate rapid-decay cycle) for which all boundary contributions vanish.

Thus, the prefactor $K$ provides a scalar gauge transformation relating the screened Toda conformal block to the Gauss--Manin period integral. After inserting all the vertices and screening, the free field current contraction becomes
\begin{equation}
    \mathbf{J}(\xi) = \mathbf{V}(\xi) +\frac{\beta\omega_1}{\xi-z} -\beta \sum_{a=1}^{n-1} \frac{\alpha_a}{\xi-x_a}.
\end{equation}
We define $\mathbf{j}(z)$ by eliminating the pole at $z$, namely $\mathbf{j}(\xi)=\mathbf{V}(\xi)-\beta\sum_a\frac{\alpha_a}{\xi-x_a}$. Since $(\alpha_a)_1=\delta_{a1}$, $j_1(z)=V_1-\frac{\beta}{z-x_1}$. On the other hand one may check directly that
\begin{equation}
    \partial_z \log \Phi= \frac{\beta}{z-x_1}, \,\, \partial_z \log \mathcal{F}=-V_1(z)+\frac{\beta}{z-x_1} =-j_1(z).
\end{equation}
This implies 
\begin{equation}
    (\partial_z+j_1(z))\mathcal{F}=0. \label{eq: annConfBlock}
\end{equation}

\paragraph{The Quantum Miura transformation.} Now we define $D=q_0 \partial_{\xi}$, then using the Wick normal ordering of Miura product
\begin{equation}
    \mathcal{M}_n=:(D+J_n) \dots (D+J_1):=\sum_{k=0}^n U_k^{(n)}(\xi)D^{n-k}.
\end{equation}
Since $\mathcal{M}_n=(D+J_n)\mathcal{M}_{n-1}$, then
\begin{equation}
    U_k^{(m)}=U^{(m-1)}_k +q_0 \partial_{\xi} U_{k-1}^{(m-1)}+J_mU_{k-1}^{(m-1)}.
\end{equation}

Now we enter the calculation at the degeneration points. Let $t=\xi-z, \,\nu=\beta/n$, then we may writee $J_1=(\beta-\nu)/t +j_1$, $J_i=-\nu/t+j_i$ for $i\geq 2$. Now recall $j_i(\xi)=V_i(\xi)-\beta\frac{\alpha_a}{\xi-x_a}$, and $j_i(\xi)$ is analytic near $\xi=z$. Therefore
\begin{equation}
    \partial_z j_i^{(m)}(z)=j_i^{(m+1)}(z).
\end{equation}
We consider the factor $g(t)=t^{\nu/q_0}$, then direct calculations yield
\begin{equation}
    gDg^{-1}=q_0 \partial_{\xi} -\frac{\nu}{t}=D-\frac{\nu}{t}.
\end{equation}
Therefore for $i\geq 2$, $D+J_i=g(D+j_i)g^{-1}$, and for $i=1$, $D+J_1=g(D+j_1+\frac{\beta}{t})g^{-1}$. The multiplication then gives
\begin{equation}
    \mathcal{M}_n=g(D+j_n)\dots(D+j_2)(D+j_1+\frac{\beta}{t})g^{-1}.
\end{equation}
Therefore all the poles are restricted to the scalar $g(t)$ and $\frac{\beta}{t}$, and 
$A:=(D+j_n)\dots(D+j_2)$ is analytic at $t=0$.

\paragraph{Two transformations of the Miura operator.}
Recall that $(\partial_z+j_1(z))\mathcal F=0$ (equation \ref{eq: annConfBlock}). Comparing this identity with the factorization of the Miura operator above, it is natural to look for a transformation which maps $\mathcal M_n$ to a differential
operator in $z$ of the form
\begin{equation}
    \mathcal A(z,\partial_z)(\partial_z+j_1(z)),
\end{equation}
where $\mathcal A(z,\partial_z)$ is a differential operator of order $n-1$. The point is that such an operator automatically annihilates $\mathcal F$. For this purpose, we need to remove the conjugation by $g(t)$ and take care of the remaining pole $\beta/t$ in the last factor of the Miura operator.

We first consider a general right normally ordered
local differential operator
\begin{equation}
    B=\sum_L b_L(t)D^L,
\end{equation}
written as a series of the operator $D$, and $b_L(t)$ is the coefficient of order $L$.  Note that  $b_L(t)$ itself is a Laurent series of  $t$, and  we use $b_{L,j}$ to denote the Laurent coefficient of $t^j$.  We define the following operator
\begin{equation}
     F_{\nu}(B)=\sum_L \sum_{j=0}^L(-1)^j \binom{L}{j}c_j\partial_z^{L-j} \circ b_{L,j}, \label{ea: trans1}
\end{equation}
where $c_0=1, \, c_j=\prod^j_{h=1}(hq_0-\nu)$.

The choice of the coefficients $c_j$ can be understood as follows. Since $gDg^{-1}=D-\nu/t$, we require
\begin{equation}
    F_\nu\left(\left(D-\frac{\nu}{t}\right)B\right) =\partial_z\circ F_\nu(B).
\end{equation}
Indeed, taking $B=t^jD^L$ and using
\begin{equation}
    \left(D-\frac{\nu}{t}\right)t^jD^L =t^jD^{L+1}+(jq_0-\nu)t^{j-1}D^L,
\end{equation}
we obtain the recursion $c_j=(jq_0-\nu)c_{j-1}$, which gives precisely the
coefficients above. Moreover, this transformation has the following property:
\begin{equation}
    F_{\nu}(gBg^{-1})=F_0(B) \label{eq: property1}.
\end{equation}
Indeed, denote $\nu_j^{[q_0]}=\nu(\nu+q_0)+\dots(\nu+(j-1)q_0)$. Then applying the Lebniz formula yields
\begin{equation}
    gD^Lg^{-1}=\sum _{k=0}^L \binom{L}{k}(-1)^k \nu_k^{[q_0]}t^{-k}D^{L-k}. \label{eq: LebnizFormula}
\end{equation}
Therefore
\begin{equation}
\begin{aligned}
    F_{\nu}(gBg^{-1})=F_{\nu}(\sum_L b_L(t)gD^Lg^{-1})=F_{\nu}\left(\sum_L b_L(t)  \sum _{j=0}^L \binom{L}{j}(-1)^j \nu_j^{[q_0]}t^{-j}D^{L-j}\right).
\end{aligned}
\end{equation}
Now we consider a single term, namely $F_{\nu}(gb(t)D^Lg^{-1})$, then 
\begin{equation}
\begin{aligned}
 F_{\nu}(gb(t)D^Lg^{-1})&=F_{\nu}\left( b_L(t)  \sum _{j=0}^L \binom{L}{j}(-1)^j \nu_j^{[q_0]}t^{-j}D^{L-j}\right) \\
 &= \sum_{j=0}^L\sum_k^{L-j} (-1)^{j+k} \binom{L-j}{k}\binom{L}{j}\nu_j^{[q_0]}c_k\partial_z^{L-j-k} \circ b_{L,j+k}
\end{aligned}
\end{equation}
Now we set $s=j+k$, then the above equation becomes
\begin{equation}
    \sum_{s=0}^L \sum_{j=0}^s (-1)^s\binom{L}{j}\binom{L-j}{s-j}\nu_j^{[q_0]} c_{s-j}\partial_z^{L-s} \circ b_{L,s}.
\end{equation}
Since $\binom{L}{j}\binom{L-j}{s-j}=\binom{L}{s}\binom{s}{j}$, we then obtain
\begin{equation}
    \sum_{s=0}^L \binom{L}{s}\sum_{j=0}^s (-1)^s\binom{s}{j}\nu_j^{[q_0]} c_{s-j}\partial_z^{L-s} \circ b_{L,s}
\end{equation}
Also note that $c_{s-j}=(q_0-\nu)^{[q_0]}_{s-j}$, therefore
\begin{equation}
    \sum_{j=0}^s \binom{s}{j}\nu_j^{[q_0]}(q_0-\nu)^{[q_0]}_{s-j}=(q_0)_s^{[q_0]}=s!q_0^s.
\end{equation}
This then proves (\ref{eq: property1}).  

Having removed the conjugation by $g(t)$, it remains to deal with the operator $A(D+j_1+\beta/t)$. Since the coefficients of $A$ are analytic at $t=0$,
the transformation $F_0$ acting on $A$ admits a particularly simple expression. We therefore introduce another transformation $R_\beta$. For an operator with analytic coefficients, namely for $A=\sum_L a_L(t)D^L$ with $a_L(t)$ analytic we define 
\begin{equation}
    R_{\beta}(A)=\sum_L \sum_{j=0}^L \binom{L}{j} (-\beta)^ja_L^{(j)}(z)\partial_z^{L-j},
\end{equation}
here $a_L^{(j)}$ denote taking the $k$th derivative respect to $t$ and take $\xi=z,t=0$. This transformation is related to (\ref{ea: trans1}) by the following equality
\begin{equation}
    F_0(A)=R_{\beta}(A).  \label{eq: ketIden}
\end{equation}

We then have the following three properties:
\begin{equation}
    \begin{aligned}
        &F_0(AD)= R_{\beta}(A)\partial_z-\beta R_{\beta}(A^{\prime}), \\
        &F_0(Af)=R_{\beta}(A)\circ f, \\
        & F_0\left(\frac{A}{t}\right)= R_{\beta}(A^{\prime}). 
    \end{aligned}
\end{equation}
We will delay the proof of these three identities as well as (\ref{eq: ketIden}) to the appendix. 
\paragraph{Construction of the $W_n$ BPZ equation.}

Now 
 \begin{equation}
 \begin{aligned}
     F_{\nu} (\mathcal{M}_n)&=F_0\left(A(D+j_1+\frac{\beta}{t})\right)=F_0(AD)+F_0(Aj_1)+F_0(A\beta/t) \\
     &= R_{\beta}(A)\partial_z-\beta R_{\beta}(A^{\prime})+R_{\beta}(A)\circ j_1+\beta R_{\beta}(A^{\prime}) = R_{\beta}(A)(\partial_z +j_1).
 \end{aligned}
 \end{equation}
Therefore
\begin{equation}
    F_{\nu}(\mathcal{M}_n) \mathcal{F} =0 . \label{eq: BPZ}
\end{equation}
As a result, we find a expression of Miura coefficients (or the generating currents of $W_n$ algebra) that vanishes $\mathcal{F}$. Then we deal with the screening/poles.  First we use the following identity:
\begin{equation}
    \partial_s \log \mathcal{F} = \frac{\partial_s \mathcal{F}}{\mathcal{F}} = \frac{\partial_s \Phi}{\Phi}=\frac{a_a}{s}-\sum_m \frac{c_m^{(a)}}{s^{m+1}}+\frac{\beta\delta_{a1}}{s-z}+\sum_{b=a\pm 1, 1\leq b \leq n-1}\frac{\beta}{s-x_b}.
\end{equation}

Set $s=x_a$ and $u=\xi-s$. Removing the pole of the full
current at the $a$ th screening insertion, we define
\begin{equation}
   \mathbf j^{[a]}(\xi) := \mathbf J(\xi)+\frac{\beta\alpha_a}{\xi-s}
  = \mathbf V(\xi)+\frac{\beta\omega_1}{\xi-z}  -\beta\sum_{b\ne a}\frac{\alpha_b}{\xi-x_b}.
\end{equation}
Write $j_i^{[a]}(\xi)=(h_i,\mathbf j^{[a]}(\xi))$. Since \(h_a-h_{a+1}=\alpha_a\), we have
\begin{equation}
  j_a^{[a]}(s)-j_{a+1}^{[a]}(s)
  =(\alpha_a,\mathbf j^{[a]}(s))
  =\partial_s\log\mathcal F .
\end{equation}
Then we calculate
\begin{equation}
\begin{aligned}
    [(D+J_{a+1})(D+J_a)]_{s,-}&= [D^2+J_{a+1}D+DJ_{a}+J_{a+1}J_a]_{s,-} \\
    &=[D^2 +(J_{a+1}+J_a)D + q_0 J_a^{\prime }+J_{a+1}J_a]_{s,-} \\
    &= \frac{q_0\beta}{u^2} -\frac{\beta^2}{u^2}+\frac{\beta(j_a^{[a]}-j_{a+1}^{[a]})}{u} \\
    &= \beta(\frac{1}{u^2}+\frac{\partial_s \log \mathcal{F}}{u}),
\end{aligned}
\end{equation}
where we've used that $q_0-\beta=1$ and we use $[...]_{s,-}$ to denote the negative power parts respect to $s$. On the other hand, for fixed $\xi$, $\partial_s(\frac{\mathcal{F}}{\xi -s}) = [\frac{1}{(\xi-s)^2}+\frac{\partial_s \log \mathcal{F}}{\xi-s}] \mathcal{F}$. Hence
\begin{equation}
    [(D+J_{a+1})(D+J_a)]_{s,-} \mathcal{F}= \beta\partial_s(\frac{\mathcal{F}}{\xi-s}). \label{eq: totalDer}
\end{equation}
Since $\mathcal{M}_n =(D+J_n)\dots(D+J_{a+2}) [(D+J_{a+1})(D+J_{a})] (D+J_{a-1}) \dots (D+J_1)$, and the screening of the $a$ th root only changes $J_a$, $J_{a+1}$, we may add $L:=(D+J_n)\dots(D+J_{a+2}),R:=(D+J_{a-1}) \dots (D+J_1)$ back to (\ref{eq: totalDer}). Then we write
\begin{equation}
    \beta\left[ L_a \frac{1}{\xi-s} R_a \right]_{s,-} = \sum_{k=2}^n C_{k,a}(\xi) D^{n-k}.
\end{equation}
Recall that the Miura expansion  is $\mathcal{M}_n= \sum_{k=0}^n U_k(\xi)D^{n-k}$, hence $[\mathcal{M}_n]_{s,-}= \sum_{k=2}^n [U_k(\xi)]_{s,-}D^{n-k}$. Here $U_0=1, U_1=0$. On the other hand, 
\begin{equation}
\begin{aligned}
    [\mathcal{M}_n]_{s,-} &= \beta \left[ L\left(\frac{1}{u^2}+\frac{\partial_s \log \mathcal{F}}{u}\right)R   \right]_{s,-} \\
    &=  \beta\left[ \partial_s\left( L\frac{1}{u}R \right) +\partial_s \log \mathcal{F}  \left( L\frac{1}{u}R  \right)   \right]_{s,-} 
\\
    &=  \beta \partial_s \left[ L\frac{1}{u}R   \right]_{s,-}+\beta\partial_s \log \mathcal{F}\left[ L\frac{1}{u}R \right]_{s,-} \\
    &=  \partial_s\left(\sum_{k=2}^n C_{k,a}(\xi) D^{n-k}\right) + \partial_s \log \mathcal{F} \left(\sum_{k=2}^n C_{k,a}(\xi) D^{n-k}  \right) \\
    &= \sum_{k=2}^n \left( \partial_s C_{k,a}(\xi)+\partial_s\log \mathcal{F}  C_{k,a}(\xi)\right)D^{n-k}.
    \end{aligned}
\end{equation}
By comparing the coefficients, we conclude that
\begin{equation}
    [U_k(\xi)]_{s,-}\mathcal{F}=(\partial_sC_{k,a})\mathcal{F}+C_{k,a}\partial_s \mathcal{F}=\partial_s(C_{k,a}\mathcal{F}).  \label{eq: totaldif}
\end{equation}

Write $\frac{1}{\xi-z} =-\sum_{s\geq 0 } \frac{\xi^s}{z^{s+1}}, \,\,\frac{1}{\xi-x_a} =-\sum_{s\geq 0} \frac{\xi^s}{x_a^{s+1}}$, then we plug it into the current
\begin{equation}
    \mathbf{J}(\xi) =\mathbf{V}(\xi) + \beta \sum_{s\geq 0 } \xi^s\left[ -\frac{\omega_1}{z^{s+1}}+\sum_a \frac{\alpha_a}{x_a^{s+1}} \right]. 
\end{equation}
Since $\partial_{c_1^{(a)}}^m\Phi=x_a^{-m}\Phi$, we can replace $x_a^{-s-1}$ by $\partial_{c_1^{(a)}}^{s+1}$. Hence
\begin{equation}
    \mathbf{H}(\xi) = \beta\sum_{s\geq 0}\xi^s \left[-\frac{\omega_1}{z^{s+1}}+\sum_a\alpha_a \partial_{c_1^{(a)}}^{s+1} \right], \label{{eq: Hamiltonian}}
\end{equation}

 Therefore the irregular Ward operator is
\begin{equation}
    \hat{U}_k(\xi) =[:U_k(\mathbf{V}+\mathbf{H}):_{c}]_{\xi=0,-},\,\, \hat{U}_k(\xi)\Phi=[U_k(\xi)]_{0,-} \Phi. \label{eq: Uoperator}
\end{equation}
Here we use $:\dots:_c$ to denote the normal ordering respect to the irregular parameters $c$, i.e first expand the Miura coefficients like the commutative variables and then move all the $c_m^{(a)}$ multiplications to the left.

Then we apply (\ref{eq: BPZ}) 
\begin{equation}
    \left[ \partial_z^n +\sum_{k=2}^n\sum_{j=0}^{n-k}E_{k,j}\partial_z^{n-k-j}\circ u_{k,j}(z) \right]\mathcal{F}=0. \label{eq: pluginBPZ}
\end{equation}
Here $E_{k,j}=(-1)^j\binom{n-k}{j}\prod_{p=1}^j(hq_0-\nu)$ is a constant coefficient and $u_{k,j}$ denotes the Laurent coefficient of $t^j$ in $U_k(z+t)$.

Now we write the Miura currents in mode expansion $U_k(\xi)= \sum_{m\in \mathbb{Z}} U_{k,m}\xi^{-m-k}$. Then near the degenerate operator $V_{-b\omega_1}(z)$, the corresponding OPE is $U_k(z+t)V_{-b\omega_1}(z)= \sum_{m\in \mathbb{Z}}t^{-m-k} (U_{k,m}V_{-b\omega_1})(z)$. Hence the Taylor coefficient $u_{k,j}$ corresponds to the descendant $U_{k,-k-j}V_{-b\omega_1}$. Therefore the insertion of the level-$n$ descendant state (one can check that the level of each term is $(n-k-j)+(k+j)=n$)
\begin{equation}
   | \chi_n \rangle=  \Bigg[L_{-1}^n+\sum_{k=2}^n\sum_{j=0}^{n-k} E_{k,j}L_{-1}^{n-k-j}\cdot U_{k,-k-j}
\Bigg] |-b\omega_1\rangle
\end{equation}
into the unintegrated free-field correlator (\ref{eq: correlator}) vanishes identically.

The poles of $U_k(\xi)$ are $0,z,x_1,\dots, x_{n-1}$. Therefore $U_k(\xi)=[U_k]_{0,-}+[U_k]_{z,-}+\sum_a[U_k]_{x_a,-}$. Note that $[U_k]_{z,-}$ has only negative powers in $t=\xi-z$, and it does not contribute to $u_{k,j}$. Then $u_{k,j}=\frac{1}{j!}\partial_{\xi}^j[U_k]_{0,-}\lvert_{\xi=z}+\sum_a \frac{1}{j!}\partial_{\xi}^j[U_k]_{x_a,-} \lvert_{\xi=z}$(Mittag-Leffler decomposition). Combing (\ref{eq: totaldif}), (\ref{eq: Uoperator}) and multiplying $\mathcal{F}$ on both sides then yield
\begin{equation}
    u_{k,j} \mathcal{F} = K \frac{1}{j!}\partial_{\xi}^j\hat{U}_k(\xi)\lvert_{\xi=z}\Phi+\sum_a \partial_{x_a}\left( \frac{1}{j!}\partial_{\xi}^jC_{k,a}(\xi)\lvert_{\xi=z}\mathcal{F} \right).
\end{equation}
For simplicity later we use the notation $\hat{U}_{k}^{[j]}(z)=\frac{1}{j!}\partial_{\xi}^j\hat{U}_k(\xi)\lvert_{\xi=z}$ and $C_{k,a}^{[j]}(z)=\frac{1}{j!}\partial_{\xi}^jC_{k,a}(\xi)\lvert_{\xi=z}$.  Then (\ref{eq: BPZ}) becomes
\begin{equation}
    \partial_z^n(K\Phi)+ \sum_{k,j}E_{k,j}\partial_z^{n-k-j}\left( K\hat{U}_k^{[j]}\Phi\right)=-\sum_a \partial_{x_a}\left[ \sum_{k,j}E_{k,j}\partial_z^{n-k-j}\left(  C_{k,a}^{[j]}(z)\mathcal{F}\right)\right]. 
\end{equation}

Now if we define $D_z=K^{-1}\partial_z K= \partial_z+\partial_z\log K$. Also note that $K^{-1}\partial_z^m(KG)=D_z^mG$ for any function $G$. The point is that RHS is a total derivative, therefore we define the BPZ operator
\begin{equation}
    \mathcal{D}_n=(D_z)^n+\sum_{k=2}^n\sum_{j=0}^{n-k} E_{k,j}(D_z)^{n-j-k} \circ \hat{U}_k^{[j]}(z),
\end{equation}
and 
\begin{equation}
    K\mathcal{D}_n \Phi =- \sum_a\partial_{x_a}\left[ \sum_{k,j}E_{k,j}\partial_z^{n-j-k}\left( C_{k,a}^{[j]}\mathcal{F}\right) \right].
\end{equation}
Since $K$ has no dependence on $x$, we can divide $K$ from both sides. If we write the the right hand side in the form $\mathcal{D}_n \Phi=\sum_a \partial_{x_a}(\mathcal{R}_a\Phi)$, then $\Phi^{-1}\mathcal{D}_n\Phi = \sum_a(\partial_{x_a}\mathcal{R}_a+\mathcal{R}_a\partial_{x_a}\log \Phi)$. Define 
\begin{equation}
    \nabla_x=d_x+d_x\log \Phi \wedge , \label{eq: GMConnection}
\end{equation}
and $\eta=\sum_a(-1)^{a-1}\mathcal{R}_adx_1 \wedge \dots \widehat{dx_a}\dots dx_l$. Then
\begin{equation}
    \Phi^{-1} (\mathcal{D}_n\Phi) d^lx = \nabla_x \eta.
\end{equation}

\paragraph{The period equation.}
To pass from the identity of forms to the period equation, we must account for the poles of the primitive $\eta$. We use the coordinates $y_a=1/x_a$ and the notation of the following subsection. Thus $\Xi\,\mathrm{vol}$ is the transformed screening density,
$D=\{f=0\}$ is its arrangement divisor, and $\nabla_y=d_y+d_y\log\Xi\wedge$. The top form representing $\mathcal D_n[\mathrm{vol}]$ is regular on the complement of $D$,
since parameter differentiation of the screening density introduces poles only along $D$. The primitive in the preceding identity may also have poles along $y_a=z^{-1}$ for $a\geq2$ and along $y_a=y_b$ for $b-a>1$. We show that inverting these additional
factors induces an injection on top twisted de Rham cohomology.

Write the parameter field as
\begin{equation}
  \mathbb K=\mathbb C(z,\mathbf c) =\mathbb K_0(c_1^{(1)},\ldots,c_1^{(\ell)}),
  \,\, \mathbb K_0 =\mathbb C\bigl(z,c_m^{(a)} \mid 1\leq a\leq\ell,\ 2\leq m\leq r\bigr). \label{eq: num58}
\end{equation}
Let $\mathfrak R_0=\mathbb K_0[\mathbf y,f^{-1}]$, and let $g$ be the product of the additional factors listed above. Removing the independent linear exponential terms from the density gives
\begin{equation}
  \Xi_0=\exp\!\left(-\sum_{a=1}^{\ell}c_1^{(a)}y_a\right)\Xi, \,\,
  \nabla_a^{(0)}=\partial_{y_a}+\partial_{y_a}\log\Xi_0 .
\end{equation}
The operators $\nabla_a^{(0)}$ commute, are independent of all $c_1^{(b)}$, and preserve both $\mathfrak R_0$ and $\mathfrak R_0[g^{-1}]$.

For either of these rings, denoted temporarily by $\mathfrak R$, put
$\mathbf c_1=(c_1^{(1)},\ldots,c_1^{(\ell)})$. Identifying top forms with their coefficients relative to $\mathrm{vol}$, the top relative twisted de Rham cohomology over $\mathbb K_0[\mathbf c_1]$ is
\begin{equation}
  \frac{\mathfrak{R}[\mathbf c_1]}{\sum_{a=1}^{\ell} (\nabla_a^{(0)}+c_1^{(a)})\,\mathfrak{R}[\mathbf c_1]} .
\end{equation}
The coordinatewise Fourier--Laplace identification \cite[\S1.3.b, parts (1)--(2)]{Sabbah:Chicago} identifies this quotient with $\mathfrak R$ as a
$\mathbb K_0$-vector space via
\begin{equation}
  [\mathbf c_1^\nu u]\longmapsto \prod_{a=1}^{\ell}(-\nabla_a^{(0)})^{\nu_a}u . \label{eq: FLaplace}
\end{equation}
Indeed, the operators commute and
$[c_1^{(a)}u]=[-\nabla_a^{(0)}u]$, so the inverse is $u\mapsto[u]$. Under this identification, further localization induces the inclusion $\mathfrak{R}_0\hookrightarrow \mathfrak{R}_0[g^{-1}]$. The induced map on cohomology remains injective after the flat base change from $\mathbb K_0[\mathbf c_1]$ to $\mathbb K$. Since the preceding Ward identity makes $\mathcal D_n[\mathrm{vol}]$ zero after inverting $g$, this class already vanishes on the original arrangement complement over $\mathbb K$. Pairing with an admissible cycle $\Gamma$ therefore gives

\begin{equation}
    \mathcal{D}_n \Psi =\int_{\Gamma} d^l x\, \mathcal{D}_n \Phi =0. \label{eq: TRUEBPZ}
\end{equation}
Hence $\mathcal{D}_n$ is the BPZ operator and (\ref{eq: TRUEBPZ}) is the BPZ equation. 

\subsection{The description of the Gauss-Manin connection twisted cohomology}

There are basically three kind of restrictions. The first relates differentiation with respect to the higher irregular times to repeated differentiation with respect to the first time. Write $p_a=\partial_{c_1^{(a)}}$. The exponential factor in $\Phi$ gives
\begin{equation}
  m\partial_{c_m^{(a)}}\Phi=x_a^{-m}\Phi=p_a^m\Phi .
\end{equation}
Thus $H_m^{(a)}\Psi=0$, where
$H_m^{(a)}=m\partial_{c_m^{(a)}}-p_a^m$ for
$1\leq a\leq\ell$ and $2\leq m\leq r$.

The second relation follows from simultaneous scaling of the insertion
points and the irregular times. Under $x_a\mapsto t x_a$, $z\mapsto tz$, and $c_m^{(a)}\mapsto t^m c_m^{(a)}$, the exponential in $\Phi$ is invariant. The algebraic factors have total degree $\sum_{a=1}^{\ell}a_a+\ell\beta$, and the volume form
$d^\ell x$ contributes a further $\ell$. Set
\begin{equation}
  \mu_0=\sum_{a=1}^{\ell}a_a+\ell(\beta+1),\qquad
  E_{\mathrm{sc}}=z\partial_z+
  \sum_{a=1}^{\ell}\sum_{m=1}^r
       m c_m^{(a)}\partial_{c_m^{(a)}}-\mu_0 .
\end{equation}
Differentiating the scaling identity at $t=1$ gives
\begin{equation}
  E_{\mathrm{sc}}\Phi
  =-\sum_{a=1}^{\ell}\partial_{x_a}(x_a\Phi).
\end{equation}
Integration over a horizontal twisted cycle with vanishing boundary terms
therefore gives $E_{\mathrm{sc}}\Psi=0$. Using the first family of relations,
we obtain $E\Psi=0$ in the form used below, with
\begin{equation}
  E=z\partial_z+\sum_{a=1}^{\ell}\sum_{m=1}^r
       c_m^{(a)}p_a^m-\mu_0 .
\end{equation}

The third relation arise from integration by part(IBP). Let us first explain the effect of those three types of restrictions: the IBP relations describe the twisted exact forms respect to the twisted differential $\nabla_x=d_x+d_x \log \Phi \wedge$, while the time relations $H^{(a)}_m$ and the Euler relations $E$ translate the parameter derivatives to the polynomial insertions. 

\paragraph{The IBP relations. }
To deal with the IBP relations, we consider the following set of vector fields: $V_j=\sum_{a=j+1}^l y_a(y_a-y_j)\partial_{y_a}$. We will later show this set of vector fields in fact generates all the IBP relations and the physical origin of $V_j$ will be discussed in section~$5.1$. First we look closely to the relations generated by $V_j$. We express $\Psi$ in the variables of $y:=1/x$, namely $\Psi= \int_{\Gamma} \Xi(y)d^ly$, here $\Xi(y)=(-z)^{\beta}\prod_{a=1}^l y_a^{\lambda_a}\prod_{a=1}^l(y_a-y_{a-1})^{\beta}e^{S(y)}$, $\lambda_a=-a_a-2-2\beta+\beta\delta_{al}$, $S(y)=\sum_{a,m} \frac{c_m^{(a)}}{m} y_a^m$. Then we consider the following period
\begin{equation}
\begin{aligned}
    0&=\int_{\Gamma} \sum_{a>j} \partial_{y_a}[y_a(y_a-y_j)\Xi] d^ly \\
    &=\int_{\Gamma}(\text{div} V_j+V_j\log \Xi)\Xi\, d^ly
\end{aligned}
\end{equation}
Let $G_j:= \text{div} V_j+V_j\log \Xi$, then we can calculate directly
\begin{equation}
    G_j(y) = \sum_{a>j,m} c_m^{(a)} (y_a^{m+1}-y_jy_a^m)-\sum_{a>j}a_ay_a+\mu_jy_j,  
\end{equation}
here $\mu_j = \sum_{a>j}a_a+(l-j)(\beta+1)$. Therefore the IBP relations generated by $V_j$ can be written as
\begin{equation}
    I_j= \sum_{a=j+1}^l\sum_{m=1}^r c_m^{(a)} (\partial_{c_1^{(a)}}^{m+1}-\partial_{c_1^{(j)}}\partial_{c_1^{(a)}}^m) - \sum_{a=j+1}a_a\partial_{c_1^{(a)}} +\mu_j\partial_{c_1^{(j)}}, \, 0\leq j\leq l-1. 
\end{equation}
Note that the poles of $\Xi(y)$ are determined by 
\begin{equation}
    f(y)=\prod_{a=1}^l y_a(y_a-y_{a-1}).\label{eq: deff}
\end{equation}
The point is that all $V_i$s are tangent to $f=0$. Indeed, for the hyperplane $y_a=0$, $V_j(y_a)=0$ for $a\leq j$ and $y_a(y_a-y_j)$ for $a>j$, therefore $y_a$ divides it. Similarly, for the hyperplane $y_a-y_{a-1}=0$, $V_j(y_a-y_{a-1})=0, y_a(y_a-y_{a-1}), (y_a-y_{a-1})(y_a+y_{a-1}-y_j)$ for $a\leq j, a=j+1,a\geq j+2$ respectively. Moreover, $M=(V^a_j)$ can be calculated directly. Indeed, 
\begin{equation}
    M=(V^a_j) = \begin{pmatrix}
y_1(y_1 - h) & y_2(y_2 - h) & \cdots & y_l(y_l - h) \\
0 & y_2(y_2 - y_1) & \cdots & y_l(y_l - y_1) \\
0 & 0 & \ddots & \vdots \\
0 & 0 & \cdots & y_l(y_l - y_{l-1}).
\end{pmatrix}
\end{equation}
Since $M$ is upper-triangular, $\det M= f$. This guarantees that $V_j$s are linear independent on the polynomial ring and that any vector field can be expressed in the form 
\begin{equation}
    \delta=\sum_jQ_j(y)V_j, \,\, Q_j \in \mathbb{C}(y).
\end{equation}
What we want to show is that when $\delta$ is tangent to $D=\{f=0 \}$, those $Q_j$s are all polynomials. Indeed, if we choose $\delta=\sum_a b_a(y)\partial_{y_a}\in \text{Der}(-\log D)$, then by Cramer's rule, 
\begin{equation}
    Q_j=\frac{\det M_j}{\det M} = \frac{\det M_j}{f}, 
\end{equation}
here $M_j$ is the matrix through replacing the $i$th row corresponding to $V_j$ by $(b_1, b_2, \dots, b_l)$.  It suffice to prove $f| \det M_j$. Suppose $q(y)=c_0+\sum_z c_ay_a$ is linear factor of $f$, then its normal vector is $c=(c_1, \dots, c_l)^T\neq 0$. Since each row of $M_j$ is a vector field tangent to $\{ q=0\}$, $M_jc \equiv 0 (\text{mod} \,q)$. In other words, this implies that on the hyperplane $q=0$, all the row vectors lies in the same $(l-1)$-dimensional tengent space, hence $\det M_j\equiv0 $, or $q|\det M_j$. We can apply this procedure to all linear factors of $f$. Since all the linear factors are distinct, their product also divides the numerator. Hence we conclude that $Q_j\in \mathbb{C}[y]$ and
\begin{equation}
    \text{Der}(-\log D) = \bigoplus_{j=0}^{l-1} \mathbb{C}[y]V_j. \label{eq: freeDecom}
\end{equation}

Recall that the rest set of relations are $H_m^{(a)}= m\partial_{c_m^{(a)}} - p^m_a,\, 2\leq m \leq r, E=z\partial_z+\sum_{a,m} c_m^{(a)}\partial_{c_1^{(a)}}^m-\mu_0$. Let $\mathcal{I}$ be the left ideal 
\begin{equation}
    \mathcal{I}= L\langle  H^{(a)}_m,E,I_0, \dots, I_{l-1}  \rangle,
\end{equation}
here $L$ denote the set the finite order linear differential operator along the directions $z, c^{(a)}_m$. For example $P=\sum_{\nu,\mathbf{k}}f_{\nu,\mathbf{k}}(z,c)\partial_z^{\nu}\prod_{a,m}\partial^{k_{a,m}}_{c_m^{(a)}} \in L$. 

\paragraph{The higher order poles.}
Finally we need to deal with higher order poles. Now we consider the hyperplane condition. The residues of those planes are
\begin{equation}
    \lambda_{\{y_a=0\}}=-a_a-2-\beta(d_a+\delta_{a1}),\, \lambda_{\{1-zy_1=0\}} = \lambda_{\{ y_{a+1}-y_a=0 \}} = \beta. 
\end{equation}
Here $d_a$ is the sum of the powers of linear terms containing $y_a$. Suppose each hyperplane and each finite local dense edge $Z$ satisfy
\begin{equation}
    \lambda_H \notin \mathbb{Z}, \,\,\lambda_{Z}:=\sum_{H\supset Z} \lambda_H \notin \mathbb{Z},
\end{equation}
here $\lambda_H$ is the degree of the corresponding hyperplane.  Then \cite{bath2024twistedlogarithmiccomplexespositively} guarantees that the natural including map
\begin{equation}
    \iota: (f\Omega^{\bullet}(\log D), \nabla_{x}) \to (\Omega^{\bullet}(*D), \nabla_{x}),\,\, \nabla_y=d+d\log \Xi \wedge. 
\end{equation}
is a quasi-isomorphism. Indeed, 
\begin{equation}
    \nabla_y(f\omega) =df\wedge \omega+fd\omega +fd\log \Xi\wedge \omega= f[d\omega+(d\log \Xi+d\log f)\wedge \omega]. \label{eq: calc1}
\end{equation}
Since by definition (\ref{eq: deff}) $d\log f = \sum_{H} \frac{dL_H}{L_H}$, here $L_H$ is the linear factor corresponding to the hyperplane $H$. Hence the multiplication change the residue by $1$. We define $\alpha_H=\lambda_H+1$. For any dense edge $Z$, let $m_z= \# \{  H:H\supset Z  \}$, then $\alpha_Z=\lambda_Z+m_Z$. From the genericity non-resonant assumption, $\alpha_H, \alpha_Z$ are not integers, hence the sufficient condition of \cite[Cor.~$3.2$b]{bath2024twistedlogarithmiccomplexespositively} is satisfied, namely
\begin{equation}
    \alpha_H \notin \mathbb{Z}_{\geq 1},\,\,\, \alpha_Z\notin \mathbb{Z}_{\geq 2}. \label{eq: condition}
\end{equation}
We work over the parameter field $K=\mathbb C(z,\mathbf c)$, with
$X=\mathbb A^\ell_K$, and write $d_y$ for the differential relative
to $K$. Set
\begin{equation}
  \nabla_\alpha = d_y+\left(\sum_H\alpha_H\,d_y\log L_H\right)\wedge .
\end{equation}
The change of coordinates $Y_a=zy_a$ identifies $D$ with the base change of the fixed complex arrangement defined by $Y_a=0$, $Y_1=1$, and $Y_{a+1}=Y_a$.

For this fixed arrangement, consider the logarithmic comparison map for $\nabla_\alpha$. Under (\ref{eq: condition}), Corollary~3.2b of Bath and Saito implies that its analytic $\mathrm{DR}^{-1}$-linearization is a quasi-isomorphism. Linearization commutes with analytification, and the linearized differentials are right $\mathcal D$-linear. Faithful flatness of analytification at the complex points therefore
gives the corresponding algebraic quasi-isomorphism. Extending scalars from $\mathbb C$ to $K$ preserves this quasi-isomorphism.

We now tensor the linearized comparison map over $\mathcal D_{X/K}$ with the rank-one left module $E_S=(\mathcal O_X,d_y+d_yS)$. Both linearized complexes are bounded complexes of flat right $\mathcal D_{X/K}$-modules: their terms are induced from
$\Omega^p_{X/K}(\log D)$, which is locally free by (\ref{eq: freeDecom}), and $\Omega^p_{X/K}(*D)$, which is flat by localization. Thus this tensor product computes the derived tensor product. On the resulting complexes the differential is $\nabla_\alpha+d_yS\wedge$, giving the algebraic quasi-isomorphism
\begin{equation}
  \bigl(\Omega^\bullet_{X/K}(\log D),\nabla^S_\alpha\bigr) \xrightarrow{\ \sim\ }
  \bigl(\Omega^\bullet_{X/K}(*D),\nabla^S_\alpha\bigr), \,\,
  \nabla^S_\alpha =d_y+\left(\sum_H\alpha_H\,d_y\log L_H+d_yS\right)\wedge .
\end{equation}
By (\ref{eq: calc1}), $\nabla_y(f\omega)=f\nabla^S_{\alpha}\omega$, hence the $f$-multiplication yields
\begin{equation}
\begin{tikzcd}[column sep=large, row sep=large]
  \bigl(\Omega_X^\bullet(\log D), \nabla_{\boldsymbol{\alpha}}^S\bigr)
    \arrow[r, hook, "\rm qis"]
    \arrow[d, "\times f"']
  &
  \bigl(\Omega_X^\bullet(*D), \nabla_{\boldsymbol{\alpha}}^S\bigr)
    \arrow[d, "\times f"]
  \\
  \bigl(f\Omega_X^\bullet(\log D), \nabla_{\Xi}\bigr)
    \arrow[r, hook]
  &
  \bigl(\Omega_X^\bullet(*D), \nabla_{\Xi}\bigr)
\end{tikzcd} \label{eq: tikzpic}
\end{equation}
By (\ref{eq: calc1}), multiplication by $f$ identifies the upper and lower
complexes in (\ref{eq: tikzpic}), so the lower comparison map is also an
algebraic quasi-isomorphism. Since $X$ is affine and the terms of both complexes are quasi-coherent, their hypercohomology is computed by their complexes of global sections. This gives
\begin{equation}
    H^k(\Gamma(X,f\Omega_X^{\bullet}(\log D)), \nabla_y) \cong H^k(\Gamma(X,\Omega_X^{\bullet}(*D)), \nabla_y). 
\end{equation}
\paragraph{The polynomial description.}
Let $C^{\bullet}=f\Omega^{\bullet}(\log D)$. Since X is an affine space, we use the global section complex to replace the corresponding cohomology. The top form is then $\Omega^l(\log D)=\mathbb{C}[y_1,\dots, y_l]\frac{\rm vol }{f}$. Then $C^l=\mathbb{C}[y_1,\dots, y_l]\rm vol$. We just proved $ $
\begin{equation}
    \Omega^{l-1}(\log D) =\bigoplus_j \mathbb{C}[y_1,\dots, y_l]\iota_{V_j} \left(\frac{\rm vol}{f} \right). 
\end{equation}
Here $\iota_{V_j}$ is the contraction with $V_j$. Multiplying $f$ on both sides, 
\begin{equation}
    C^{l-1}= \bigoplus_j  \mathbb{C}[y_1,\dots, y_l]\iota_{V_j} \rm vol .
\end{equation}
Hence any $l-1$-form can be written as $\eta=\sum_ju_j(y)\iota_{V_j}\text{vol},\, u_j\in \mathbb{C}[y_1,\dots, y_l]$. 
\begin{equation}
\begin{aligned}
    \nabla_y(u\iota_{V_j} \text{vol})&= du\wedge \iota_{V_j}\text{vol} +ud(\iota_{V_j} \text{vol}) + ud\log\Xi\wedge\iota_{V_j} \rm vol\\
    &=V_j(u) \text{vol} +u(\text{div} V_j) \text{vol} +u (V_j\log\Xi) \text{vol} \\
    &= [V_j(u)+uG_j] \text{vol}. 
\end{aligned}
\end{equation}
Here we recall that $G_j = \text{div} V_j+V_j\log \Xi$. Hence 
\begin{equation} \label{eq: twisted-homology}
\begin{aligned}
    H^l(C^{\bullet},\nabla_y) &=\frac{C^l}{\nabla_y C^{l-1}}=\frac{\mathbb{C}[y_1,\dots,y_l]\text{vol}}{\{ \sum_j [V_j(u_j)+G_ju_j]\text{vol},: u_j\in \mathbb{C}[y_1,\dots,y_l] \}} \\
    &= \frac{\mathbb{C}[y_1,\dots,y_l]}{\sum_j \{ V_j(u)+G_ju: u\in \mathbb{C}[y_1,\dots,y_l] \}}. 
\end{aligned}
\end{equation}

\paragraph{Isomorphism of differential modules. }
We now show that the cohomological description above gives rise to an isomorphism of differential modules. Let $\mathbb K=\mathbb C(z,\mathbf c),\,
\mathcal A=\mathbb K[y_1,\dots,y_l]$, and denote $p_a=\partial_{c_1^{(a)}},\, p_0=y_0=z^{-1}$. Here $L$ is taken to be the ring of differential
operators over $\mathbb K$. We introduce the normal-ordered substitution map
\begin{equation}
    \mathfrak Q:\mathcal A\longrightarrow L,\,\, \mathfrak Q\left(
    \sum_{\mathbf k}u_{\mathbf k}y^{\mathbf k} \right)=
    \sum_{\mathbf k}u_{\mathbf k}p^{\mathbf k}.
\end{equation}
In particular, $\mathfrak Q(G_j)=I_j$. The key observation is that for any $u\in\mathcal A$,
\begin{equation}
    \mathfrak Q\left(V_j(u)+G_ju\right) =\mathfrak Q(u)I_j.
    \label{eq: IBPintertwining}
\end{equation}
Indeed, by $\mathbb K$-linearity, it suffices to consider $u=y^{\mathbf k}$. 
Using the commutation relation $[p_b,c_m^{(a)}]=\delta_{ab}\delta_{m1}$, we obtain
\begin{equation}
    p^{\mathbf k}c_m^{(a)} = c_m^{(a)}p^{\mathbf k} +\delta_{m1}k_a p^{\mathbf k-\mathbf e_a}.
\end{equation}
Consequently,
\begin{equation}
\begin{aligned}
    p^{\mathbf k}I_j &= \mathfrak Q(y^{\mathbf k}G_j) +\sum_{a>j}k_a p^{\mathbf k-\mathbf e_a} (p_a^2-p_jp_a)\\
    &= \mathfrak Q(y^{\mathbf k}G_j) +\mathfrak Q\left( V_j(y^{\mathbf k}) \right).
\end{aligned}
\end{equation}
This proves (\ref{eq: IBPintertwining}). Hence, the operators $I_j$ generate the relations arising from polynomial logarithmic integration by parts.

Let $M_{\rm GM}$ denote the top-degree relative twisted de Rham cohomology, equipped with its Gauss--Manin connection. Then we consider the natural $L$-module morphism
\begin{equation}
    \pi:L\longrightarrow\mathcal M_{\rm GM},\,\, P\longmapsto P\cdot[\mathrm{vol}],
\end{equation}
since $\pi(\mathfrak Q(u))=[u\,\mathrm{vol}]$ for every $u\in\mathcal A$, the cohomological description established above implies that $\pi$ is surjective.

Moreover, the relations $H_m^{(a)}$, $E$ and $I_j$
hold in twisted de Rham cohomology. Hence $\mathcal I\subseteq\ker\pi$, and $\pi$ descends to a surjective morphism
\begin{equation}
    \bar\pi:L/\mathcal I\longrightarrow  M_{\rm GM}.
\end{equation}

Conversely, suppose that $P\in\ker\pi$. Using the relations $H_m^{(a)}$ and $E$, we may
eliminate the derivatives $\partial_{c_m^{(a)}}$ for $m\geq 2$ and $\partial_z$ modulo the left ideal $\mathcal I$. More precisely, by successively commuting these derivatives to the right and using the corresponding relations, we obtain
\begin{equation}
    P\equiv\mathfrak Q(u)\pmod{\mathcal I}
\end{equation}
for some $u\in\mathcal A$.

Since $\pi(P)=0$, we have $[u\,\mathrm{vol}]=0$. By the cohomological description above, there exist polynomials $u_j\in\mathcal A$ such that
\begin{equation}
    u=\sum_{j=0}^{l-1} \left(V_j(u_j)+G_ju_j\right).
\end{equation}
Applying (\ref{eq: IBPintertwining}), we obtain
\begin{equation}
\begin{aligned}
    \mathfrak Q(u) &= \sum_{j=0}^{l-1} \mathfrak Q\left(V_j(u_j)+G_ju_j\right)
    = \sum_{j=0}^{l-1}\mathfrak Q(u_j)I_j \in\mathcal I.
\end{aligned}
\end{equation}
Therefore $P\in\mathcal I$, which proves that $\ker\pi=\mathcal I$. We thus obtain the isomorphism of differential modules
\begin{equation}
    L/\mathcal I\cong M_{\rm GM}.
    \label{eq: GMmoduleIsomorphism}
\end{equation}

\subsection{Solutions to BPZ and the GM twisted cohomology}
Section~3.1 shows that $\mathcal D_n$ acting on the reduced screening
density gives a total derivative. Hence every admissible period
$\Psi_\Gamma$ satisfies $\mathcal D_n\Psi_\Gamma=0$. Section~3.2
identifies the full annihilator of the basic class $[\mathrm{vol}]$
with the left ideal $I$ generated by the time, Euler, and
integration-by-parts relations. Thus $\mathcal D_n\in \mathcal{I}$, and the
isomorphism $M_{\mathrm{GM}}\simeq L/\mathcal{I}$ identifies the local
Gauss--Manin solutions with the subspace of scalar BPZ solutions
satisfying these relations. 

\paragraph{Dimension of $M_{\rm GM}$.}
In fact, we can calculate the dimension of $M_{\rm GM}$ and give an explicit basis of it. Indeed, under the non-resonance condition and for generic $C_a=c_r^{(a)}$ with $r\geq 1$, we have
\begin{equation}
    \text{rank}\, M_{\rm GM} = (r+1)^{n-1},
\end{equation}
and $\{[y_1^{i_1}\cdots y_{n-1}^{i_{n-1}}\mathrm{vol}] \;|\; 0\leq i_a\leq r\}$ forms a basis of $M_{\rm GM}$. This can be shown as follows. Write $T_j=V_j+G_j$ and take
$\ell=n-1$. Then (\ref{eq: twisted-homology}) becomes
\begin{equation}
    M_{\rm GM}\simeq
    \frac{A}{\sum_{j=0}^{\ell-1}T_j(A)},
    \qquad A=\mathbb K[y_1,\dots,y_\ell].
\end{equation}

The highest-degree part of $T_j$ with respect to the total degree in $y_1,\dots,y_\ell$ is the multiplication operator
\begin{equation}
    F_j=\sum_{a>j}C_a y_a^r(y_a-\bar{y}_j),
\end{equation}
where $\bar{y}_0=0$ and $\bar{y}_j=y_j$ for $j\geq 1$. The key observation is that
$F_{j-1}-F_j=(y_j-\bar y_{j-1})\sum_{a\geq j}C_a y_a^r$, where we set $F_\ell=0$. Now we take $C_a=s^{a-1}$ and normalize $F_{j-1}$ by $\widetilde{F}_{j-1}=s^{-j+1}F_{j-1}
=\sum_{a=j}^{\ell}s^{a-j}y_a^r(y_a-\bar{y}_{j-1})$. Sending $s$ to zero then yields
\begin{equation}
    \left.\widetilde{F}_{j-1}\right|_{s=0}
    =y_j^r(y_j-\bar{y}_{j-1}).
\end{equation}
Let $R_1=\mathbb{C}[y_1]/(y_1^{r+1})$. Clearly, a basis is given by $1,y_1,\dots,y_1^r$. Now we consider $R_2:=R_1[y_2]/(y_2^{r+1}-y_1y_2^r)$.
Since $y_2^{r+1}-y_1y_2^r$ is a monic polynomial in $y_2$, we can uniquely write any element of $R_2$ in the form $f_0(y_1)+f_1(y_1)y_2+\dots+f_r(y_1)y_2^r$,
where $f_i\in R_1$. Hence $R_2$ is a free $R_1$-module of rank $r+1$,
which implies $\dim_{\mathbb{C}}R_2=(r+1)^2$. This can be done recursively by defining
$R_j=R_{j-1}[y_j]/(\widetilde{F}_{j-1}|_{s=0})$.
Therefore,
\begin{equation}
    \mathbb C[y_1,\ldots,y_\ell]/
    (\widetilde{F}_0|_{s=0},\ldots,
    \widetilde{F}_{\ell-1}|_{s=0})
    \simeq \bigoplus_{0\leq i_a\leq r}
    \mathbb C\,y_1^{i_1}\cdots y_\ell^{i_\ell}.
\end{equation}

We now return to generic $C_a$. Denote the above set of monomials by $\mathcal B$. For each fixed degree $d$, the monomials in $\mathcal B$ of degree $d$, together with
\begin{equation}
    y^\nu F_j,\,\, |\nu|=d-r-1,\,\, 0\leq j<\ell,
\end{equation}
span the space of homogeneous polynomials of degree $d$. Indeed, the corresponding coefficient matrix has full rank at $s=0$ after the above normalization. Hence at least one of its maximal minors is nonzero for generic $s$. Since the
normalization is invertible for $s\neq 0$, the original coefficient matrix also has full rank for generic $C_a$. Here it suffices to consider $d\leq r\ell+1$, since all
monomials of degree $r\ell+1$ then belong to the ideal $(F_0,\ldots,F_{\ell-1})$, and so do all their multiples.

It follows that $A/(F_0,\ldots,F_{\ell-1})$ is finite dimensional. Since we have $\ell$ homogeneous polynomials in $\ell$ variables, they form a regular sequence. Hence
the Hilbert series of the quotient is given by
\begin{equation}
    \frac{(1-t^{r+1})^\ell}{(1-t)^\ell}
    =(1+t+\cdots+t^r)^\ell.
\end{equation}
Setting $t=1$, we obtain $(r+1)^\ell$, which is precisely the number of monomials in $\mathcal B$. Therefore $\mathcal B$ forms a basis of
$A/(F_0,\ldots,F_{\ell-1})$.

Now replacing $F_j u$ by $T_j(u)$ only introduces terms of lower degree. Hence by successively reducing the highest-degree terms, we see that the classes of
$\mathcal B$ also span $M_{\rm GM}$. It remains to check that no additional relations arise from the cancellation of the highest-degree terms. For this purpose, we observe that for $i<j$, a direct calculation gives
\begin{equation}
    [T_i,T_j]=(y_j-y_i)T_j.
\end{equation}
Since $V_j(y_j-y_i)=0$, we have for any $w\in A$,
\begin{equation}
    T_i(T_j(w))-T_j\big(T_i(w)+(y_j-y_i)w\big)=0.
    \label{eq: T-commutator}
\end{equation}
Here we recall that $y_0=z^{-1}$.

Consider any nonzero polynomial $P=\sum_j T_j(u_j)$ and choose such a representation with $d=\max_j\deg u_j$ as small as possible. If the terms of degree $d+r+1$ cancel, then
\begin{equation}
    \sum_j F_j u_j^{(d)}=0,
\end{equation}
where $u_j^{(d)}$ denotes the homogeneous part of $u_j$ of degree $d$. Since the $F_j$ form a regular sequence, all such relations are generated by the Koszul relations.
Namely, writing $e_j$ for the standard basis vectors, we have
\begin{equation}
    (u_j^{(d)})_j
    =\sum_{i<j}w_{ij}(F_j e_i-F_i e_j),
\end{equation}
where $w_{ij}$ are homogeneous polynomials of degree $d-r-1$. By (\ref{eq: T-commutator}), we can subtract
\begin{equation}
    \sum_{i<j}\left[
    T_j(w_{ij})e_i
    -\big(T_i(w_{ij})+(y_j-y_i)w_{ij}\big)e_j
    \right]
\end{equation}
from $(u_j)_j$ without changing $P$. This removes all terms of degree $d$ in $(u_j)_j$,
contradicting the minimality of $d$.

Therefore the highest-degree part of any nonzero polynomial in $\sum_j T_j(A)$ belongs to the ideal $(F_0,\ldots,F_{\ell-1})$. Since $\mathcal B$ forms a basis modulo this ideal, no nonzero linear combination of its monomials can belong to $\sum_j T_j(A)$.
This establishes the linear independence of the corresponding classes in $M_{\rm GM}$ and completes the calculation of its rank.

\paragraph{$A_1$ example.} In type $A_1$ (one simple root), the correspondence is an isomorphism for every irregular rank $r\geq1$. Indeed, over the parameter field,
the BPZ, Euler, and higher-time operators generate the full annihilator,
so that
\begin{equation}
  L\big/L\langle \mathcal D_2,E,H_m^{(1)}\ (2\leq m\leq r)\rangle
  \;\simeq\; M_{\mathrm{GM}} .
\end{equation}
Indeed, one can check that $I_0= \frac{z^3}{2}[H_2,\mathcal{D}_2]-(h-p)E$ for $r\geq 2$. For $r=1$, there is no $H_2$. We obtain $\mathcal{D}_2= h(\beta+c_1h) I_0 (\text{mod}  LE)$. Thus, at a generic point, every local solution of this scalar system corresponds uniquely to a solution of the Gauss--Manin system, and conversely. At $r=1$, this recovers the two-marked-point, one-screening BPZ/KZ-type correspondence~\cite{Haghighat:2023vzu}: in their normalization the flat vector is $(\partial_{z_1}\phi,\partial_{z_2}\phi)$, and the scalar block is recovered from the translation identity
$(\partial_{z_1}+\partial_{z_2})\phi=c_1\phi$ for
$c_1=\Lambda/b_{\mathrm{HLR}}^2\ne0$. The isomorphism above extends this equivalence to arbitrary irregular rank.

For higher Lie rank $n\geq 2$ and irregular rank $r\geq2$, the
finite-rank Gauss--Manin system selects a proper subspace of the local
solutions of the scalar BPZ equation at a generic point. Indeed,
$\mathcal D_n\Psi=0$ is a single PDE in $z$ and the irregular times,
so its local solutions admit functional Cauchy data on a noncharacteristic
hypersurface. The time, Euler, and screening integration-by-parts relations
cut out the finite-dimensional space of solutions of $L/\mathcal{I}$ within this
larger space.

\subsection{The multi-screening GM periods}

We briefly discuss the multi-screening generalization in this section. Let $\mathbf{N}=(N_1,\dots, N_{n-1})$, $N=\sum_{a=1}^{n-1}N_a$. For each simple root $\alpha_a$ we introduce $N_a$ screening variables, namely $x_{a,1},\ldots,x_{a,N_a}$, and consider the correlation function
\begin{equation}
    \mathcal{F}=\left\langle V_{\alpha_{\infty}}(\infty) V_{-b\omega_1}(z) \prod_{a=1}^{n-1}\prod_{i=1}^{N_a}V_{b\alpha_a}(x_{a,i})I_{\lambda}^{(r)}(0) \right\rangle. 
\end{equation}
Here the momentum at infinity is adjusted to keep the charge conserved. $\mathcal{F}$ can be written as $\mathcal{F}=K(z,\mathbf{c})\Phi_{\mathbf{N}}$, where
\begin{equation}
\begin{aligned}
\Phi_{\boldsymbol N}
={}&\prod_{a,i}x_{a,i}^{a_a}\prod_{i=1}^{N_1}(x_{1,i}-z)^\beta\times
\prod_a\prod_{i<j}(x_{a,i}-x_{a,j})^{-2\beta} \times \prod_{a=1}^{n-2}
\prod_{i=1}^{N_a} \prod_{j=1}^{N_{a+1}} (x_{a,i}-x_{a+1,j})^\beta \\
&\times\exp\left( \sum_{a,i}\sum_{m=1}^r \frac{c_m^{(a)}}{m x_{a,i}^m} \right).
\end{aligned}
\end{equation}

Now, the equation (\ref{eq: pluginBPZ}) is independent of $\mathbf{N}$. Indeed, the parameters occurred in (\ref{eq: pluginBPZ}) are purely derived from null relations of the completely degenerate field. We then fix a screening $s=x_{a,i}$. For the multi-screening integrand, we can write the free current
\begin{equation}
    \mathbf{J}(\xi)= -\frac{\beta \alpha_a}{\xi-s}+\mathbf{j}^{[a,i]} (\xi),  
\end{equation}
here $\mathbf{j}^{[a,i]}$ contains the contribution from all the other screenings. One may check that $j_a^{[a,i]}(s)-j_{a+1}^{[a,i]}(s) =\partial_s\log\mathcal F$. Indeed, the left term contains an extra $-2\beta \sum_{j\neq i } \frac{1}{x_{a,i}-x_{a,j}}$, while the right term contains exactly the same term. As a result, (\ref{eq: totalDer}) holds in exactly the same way. Moreover, only $J_a,J_{a+1}$ depends on this specific $s$, so we can put all the Miura factors back. Thus,
\begin{equation}
[U_k(\xi)]_{x_{a,i},-}\mathcal F= \partial_{x_{a,i}} \left(C_{k,a,i}(\xi)\mathcal F\right).
\end{equation}
Let $y_{a,i}=x_{a,i}^{-1}$ and $p^{(a)}_m=\sum^{N_a}_{i=1} y_{a,i}^m$. Then
\begin{equation}
m\partial_{c_m^{(a)}}\Phi_{\mathbf{N}} = p_m^{(a)}\Phi_{\mathbf{N}}, \,\, 1\leq m\leq r.
\end{equation}
On the other hand, by the fundamental theorem of symmetric polynomials, 
\begin{equation}
\mathbb C[y_{a,1},\ldots,y_{a,N_a}]^{S_{N_a}} = \mathbb C[p_1^{(a)},\ldots,p_{N_a}^{(a)}].
\end{equation}
Therefore, for any $m\geq 1$, there exists a unique polynomial $P_m^{(N_a)}$ such that
$p^{(a)}_m =P_m^{(N_a)} (p_1^{(a)}, \dots, p^{(a)}_{N_a})$. Therefore, if $r\geq \max_a N_a $, we can define differential operator with constant coefficients
\begin{equation}
    \hat{p}_m^{(a)} := P_m^{(N_a)} (\partial_{c_1^{(a)}}, 2\partial_{c_2^{(a)}}, \dots, N_a\partial_{c^{(a)}_{N_a}}) ,
\end{equation}
and for $N_a=0$ set $\hat{p}_m^{(a)}=0$. For any polynomial $P$, we have
\begin{equation}
    P(\hat{p}_m^{(a)}) \Phi_{\mathbf{N}} = P(p_m^{(a)}) \Phi_{\mathbf{N}}. 
\end{equation}
Then (\ref{{eq: Hamiltonian}}), (\ref{eq: Uoperator}) can be generalized to
\begin{equation}
H_{\mathbf{N}}(\xi) = \beta\sum_{s\geq0}\xi^s \left[ -\frac{\omega_1}{z^{s+1}}
+\sum_{a=1}^{n-1} \alpha_a\widehat p_{s+1}^{(a)} \right], \,\widehat U_{k,\mathbf{N}}(\xi)=\left[ :U_k(V+H_{\boldsymbol N}):_c \right]_{\xi=0,-}.
\end{equation}
The action on $\Phi_{\mathbf{N}}$ is strictly $\widehat U_{k,\boldsymbol N}(\xi)
\Phi_{\boldsymbol N} = [U_k(\xi)]_{0,-}\Phi_{\boldsymbol N}$. Recall that $D_z=K^{-1}\partial_z K$, and $\widehat U_{k,\boldsymbol N}^{[j]}(z) =\left.
\frac1{j!} \partial_\xi^j \widehat U_{k,\boldsymbol N}(\xi)\right|_{\xi=z}$. We define 

\begin{equation}
\mathcal D_{n,\mathbf N} = D_z^n+ \sum_{k=2}^n
\sum_{j=0}^{n-k} E_{k,j} D_z^{n-k-j} \circ \widehat U_{k,\mathbf N}^{[j]}(z).
\end{equation}

The remaining argument proceeds as in Section~3.1. Indeed, the screening poles again give rise to total derivatives, so that
\begin{equation}
    \mathcal D_{n,\mathbf N}\Phi_{\mathbf N} = \sum_{a=1}^{n-1}\sum_{i=1}^{N_a}
    \partial_{x_{a,i}} \left(R_{a,i}\Phi_{\mathbf N}\right).
\end{equation}
Writing $N=\sum_a N_a$ and $\mathrm{vol}=\bigwedge_{a,i}dx_{a,i}$, we define
\begin{equation}
    \eta_{\mathbf N} = \sum_{a,i}R_{a,i} \iota_{\partial_{x_{a,i}}}\mathrm{vol}.
\end{equation}
The primitive $\eta_{\mathbf N}$ may have additional poles along the same types of divisors as in Section~3.1, but we can show that the localization argument extends to the present case. Indeed, For each color $a$, let $q_m^{(a)}=p_m^{(a)}/m$ and consider the Vandermonde matrix $V_a=(y_{a,i}^{m-1})_{1\leq m,i\leq N_a}$. Since all same-color diagonals are included in $D_{\mathbf N}$, $\det V_a$ is invertible on the arrangement complement. Therefore, we may define $\delta_{a,m}=\sum_{i=1}^{N_a}(V_a^{-1})_{im}\partial_{y_{a,i}}$ and then $\delta_{a,m}q_k^{(b)}=\delta_{ab}\delta_{mk}$. These derivations commute as their commutators annihilate all $q_k^{(b)}$ plus that the Vandermonde matrices are invertible.

As $r\geq\max_a N_a$, we write
\begin{equation}
    \Xi_{\mathbf N} =\exp\left( \sum_a\sum_{m=1}^{N_a}c_m^{(a)}q_m^{(a)} \right)\Xi_0,
\end{equation}
where $\Xi_0$ is independent of the times that are already displayed in the exponential. Now we set $P_{a,m}=\delta_{a,m} +\operatorname{div}\delta_{a,m}+\delta_{a,m}\log\Xi_0$. These operators commute by the divergence identity $\operatorname{div}[X,Y] =X(\operatorname{div}Y)-Y(\operatorname{div}X)$. Moreover,
\begin{equation}
    \nabla_y(f\iota_{\delta_{a,m}}\mathrm{vol}_y) =(P_{a,m}+c_m^{(a)})f\,\mathrm{vol}_y.
\end{equation}
Since the $\delta_{a,m}$ form a basis of derivations, the Fourier--Laplace argument of
(\ref{eq: num58})--(\ref{eq: FLaplace}) applies exactly the same, with the independent
parameters $c_m^{(a)}$, $1\leq m\leq N_a$.
Thus further localization induces an injection on top twisted de Rham cohomology. As a consequence, $D_{n,\mathbf N}[\mathrm{vol}]=0$ already holds
on the original arrangement complement. Hence $\eta_{\mathbf N}\in \Omega^{N-1}(*D_{\boldsymbol N})$, and
\begin{equation}
    \Phi_{\mathbf N}^{-1} (\mathcal D_{n,\mathbf N}\Phi_{\mathbf N}) \,\mathrm{vol}
    =\nabla_x\eta_{\mathbf N}.
\end{equation}
For every admissible screening cycle $\Gamma$ under the same assumptions as in Section~3.1, we obtain
\begin{equation}
    \mathcal D_{n,\mathbf N} \Psi_{\mathbf N}=0. 
\end{equation}

We mention that the IBP relations as well as the results in section~3 are not generalized yet.   
 
\section{The KZ side}
The twisted de Rham differential is 
\begin{equation}
    \nabla_x = d_x + d_x \log \Phi \wedge,
\end{equation}
and the Gauss-Manin time action is given by $\nabla_{\mu}= \partial_{\mu}+\partial_{\mu} \log \Phi \wedge $. Therefore 
\begin{equation}
    \nabla_{c_m^{(a)}} [f d^{l}x ]= \left[\left( \partial_{c_m^{(a)}}f + \frac{y_a^m}{m}f  \right) d^l x  \right]. 
\end{equation}

We consider the Lie algebra $\mathfrak{g}= \mathfrak{sl}_n$ and the insertion points $t_{I}$. We use $\alpha_a,\,a=1,2,\dots,n-1$ to denote the simple roots of $\mathfrak{g}$. At each point $t_I$ there is a highest-weight representation $V_{\Lambda_I(\epsilon)}$, so the total representation is
\begin{equation}
    \mathcal{V}_{\epsilon} = \bigotimes_I V_{\Lambda_I(\epsilon )} .
\end{equation}
At the marked point \(t_z=z\), we take
\(V_{\Lambda_z}=L(\omega_1)\cong\mathbb C^n\), the defining
representation of \(\mathfrak{sl}_n\). At the origin and at the
moving collision points \(t_{ai}=u_{ai}\), we take the Verma
modules \(M_{\Lambda_0(\epsilon)}\) and
\(M_{\Lambda_{ai}(\epsilon)}\), respectively.
We denote their highest-weight vectors by \(v_I\).
The $a$th screening corresponds to lowering the simple root $\alpha_a$. Therefore we choose
\begin{equation}
    E_{\epsilon} = \left( \bigotimes_I V_{\Lambda_I(\epsilon)}\right)_{\Lambda_{\rm tot}-\sum_a N_a \alpha_a}, \label{eq: WtSp}
\end{equation}
here $\Lambda_{\rm tot }=\sum \Lambda_{I}(\epsilon)$ and $N_a$ is the number of the $a$th screenings. In our case $N_a=1, a=1,2,\dots,n-1$. We use the full weight space \(E_\epsilon\) in (\ref{eq: WtSp}). The Schechtman--Varchenko hypergeometric periods \cite{SchechtmanVarchenko} take values in its singular subspace. 

More precisely, in our case with one screening for each simple root, the integral representation takes the form
\begin{equation}
    \mathbf F_\epsilon(t) =K_\epsilon(t)\int_\Gamma \Phi_\epsilon(x;t)w(x;t)d^\ell x,
\end{equation}
where $w(x;t)$ is the $E_\epsilon$-valued rational weight function and $K_\epsilon\Phi_\epsilon$ is the master function with the factor $1/\kappa$ included in the exponents. Here we write
\begin{equation}
    K_\epsilon(t) =\prod_{I<J}(t_I-t_J)^{(\Lambda_I,\Lambda_J)/\kappa},
\end{equation}
and
\begin{equation}
    \Phi_\epsilon(x;t) =\prod_{a,I}(x_a-t_I)^{-(\alpha_a,\Lambda_I)/\kappa}
    \prod_{a<b}(x_a-x_b)^{(\alpha_a,\alpha_b)/\kappa}. \label{eq: KZmasterFunction}
\end{equation}
In particular, since $K_\epsilon$ is independent of the screening variables, we can separate it from the integral.

The Casimir operator (or Gaudin Hamiltonian) is 
\begin{equation}
    H_I= \sum_{J \neq I} \frac{\Omega^{(IJ)}}{t_I-t_J},
\end{equation}
and the KZ equation can be written as 
\begin{equation}
    \kappa \partial_{t_I}  \mathbf{F}_{\epsilon} = H_I \mathbf{F}_{\epsilon},\,\, \mathbf{F}_{\epsilon} \in E_{\epsilon}. 
\end{equation}
Therefore the KZ connection is $\kappa \partial_{t_I}-H_I$. 

Confluent hypergeometric integral representations were also studied by Nagoya and Sun \cite{Nagoya_2010,Nagoya_2011}. Using the Wakimoto realization, they constructed confluent primary fields and the corresponding screening integrals for arbitrary simple Lie algebras and Poincar\'e ranks. In particular, the scalar part of their integral
representation reproduces the irregular screening density considered in Section 3, up to the external contraction factor. They also constructed explicit confluent KZ equations and integral representations of their solutions for $\mathfrak{sl}_N$ with Poincar\'e rank two at infinity.

In the following, we start from the regular Schechtman--Varchenko integral representation and introduce a collision procedure which allows us to simultaneously keep track of the KZ connection and the corresponding twisted cohomology.

\subsection{The collision construction}

We first introduce the following collision polynomial
\begin{equation}
    P_a(x,\epsilon) = x^r + \epsilon \sum_{m=1}^r  \frac{c_m^{(a)}}{m} x^{r-m}.  \label{eq: Pa}
\end{equation}
$P_a(x,\epsilon)$ admits the property that 
\begin{equation}
    \frac{P_a(x,\epsilon)}{x^r} = 1+\epsilon S_a, \,\, \left( \frac{P_a(x,\epsilon)}{x^r}\right)^{1/\epsilon} = \exp\left[\frac{\log(1+\epsilon S_a)}{\epsilon}  \right] \to e^{S_a}. \label{eq: GMlimit}
\end{equation}\
In other words, the $\epsilon \to 0$ limit recovers the GM integrand $\Phi$. Since $P_{a,\epsilon}$ is a polynomial, we can decompose it to $\prod_{i=1}^r(x-u_{ai})$. On the other hands, the screening master function of KZ is (\ref{eq: KZmasterFunction}).

We choose the inserting points $t_0=0, t_{ai}=u_{ai}, t_z=z$, fix the KZ coupling $\beta=-\kappa^{-1}$, and let $\Lambda_0=-\kappa \sum_a (a_a-r/\epsilon)\omega_a$, $\Lambda_{ai}=-\kappa \omega_a/\epsilon$, $\Lambda_z=\omega_1$. Then under this choice, the master function turns into
\begin{equation}
\begin{aligned}
    \Phi_{\epsilon} &= \prod_a x_a^{a_a-r/\epsilon}(x_1-z)^{\beta} \prod_{a<l}(x_a-x_{a+1})^{\beta} \prod_{a,i}(x_a-u_{ai})^{1/\epsilon } \\
    &=\prod_a (1+\epsilon S_a)^{1/\epsilon} \Phi_{\rm alg}= \prod_a\left( \frac{P_a(x;\epsilon)}{x^r} \right)^{1/\epsilon}\Phi_{\rm alg},
\end{aligned}
\end{equation}
here $\Phi_{\rm alg}$ denotes the non-exponential part of $\Phi$. By (\ref{eq: GMlimit}), $\Phi_\epsilon \to \Phi$ as $\epsilon \to 0$.

Since $u_{ai}s$ are the roots of \ref{eq: Pa}, namely $P_a(u_{ai};\epsilon)=0$, then
\begin{equation}
    P_a^{\prime} \frac{\partial u_{ai}}{\partial c_m^{(a)}}+\frac{\epsilon}{m}u_{ai}^{r-m}=0  \implies \frac{\partial u_{bi}}{\partial c_m^{(a)}} =-\delta_{ab} \frac{\epsilon}{m} \frac{u_{ai}^{r-m}}{P_a^{\prime}(u_{ai})}.  \label{eq: irrTimeDer}
\end{equation}
When the roots are all distinct, then the matrix $(\frac{\partial u_{bi}}{\partial c_m^{(a)}})$ is the product of a nonzero diagonal matrix and the Vandermonde matrix, therefore invertible. Therefore, our construction keeps all the irregular times. 

Recall $\mathbb{K}:=\mathbb{C}(z,\mathbf{c})$ and we define the ring
\begin{equation}
    R=\mathbb{K}[x_1^{\pm1}, \dots, x_l^{\pm 1}, (x_1-z)^{-1},(x_1-x_2)^{-1}, \dots, (x_{l-1}-x_l)^{-1}]. 
\end{equation}
Let $\epsilon=\tau^r$ and $u_{ai}=\tau v_{ai}$. Therefore (\ref{eq: irrTimeDer}) then turns to
\begin{equation}
    v_{ai}^r+\frac{c_r^{(a)}}{r}+\sum_{m<r}\frac{c_m^{(a)}}{m}\tau^{r-m} v_{ai}^{r-m}=0 . 
\end{equation}
When $c_r^{(a)} \neq 0$, the roots of $\tau=0$ satisfy 
\begin{equation}
    v_{ai}(0)^r =-\frac{c_r^{(a)}}{r},
\end{equation}
Suppose the roots $v_{ai} \in \mathbb{K}^{\prime} $, here $\mathbb{K}^\prime{}$ is a finite algebraic extention, then $u_{ai}\in \tau \mathbb{K}^{\prime}[[\tau]]$. Also, we have
\begin{equation}
    \frac{1}{x_a-u_{bi}} =\sum_{k \geq 0 } \frac{u_{bi}^k}{x_a^{k+1}} \in (R \otimes_{\mathbb{K}} \mathbb{K}^{\prime}) [[\tau]]. \label{eq: expansion}
\end{equation}

\subsection{The intertwining relation}

Consider $f=K_{\epsilon}^{-1}\mathbf{F}_{\epsilon}$, then the chain rule yields
\begin{equation}
    \partial_{\mu} f= \left( \frac{1}{\kappa}\sum_I(\partial_{\mu}t_I)H_I-\partial_{\mu} \log K_{\epsilon} \mathbf{1}   \right)f. \label{eq: chr}
\end{equation}
Writing $\partial_{\mu}f=B_{\mu}f$ and substituting (\ref{eq: irrTimeDer}) into (\ref{eq: chr}), we obtain
\begin{equation}
    B_{c_m^{(a)}} = -\frac{\epsilon}{m \kappa} \sum_i \frac{u_{ai}^{r-m}}{P_a^{\prime}(u_{ai})}H_{ai} - \partial_{c_m^{(a)}} \log K_{\epsilon} \mathbf{1}. 
\end{equation}

Since $\partial_{\mu}(qf)= \partial_{\mu}q f+q \partial_{\mu}f=(\partial_{\mu}q+qB_{\mu})f=(\mathcal{D}_{\mu} q)f$, we define the dual pull-back connection
\begin{equation}
    \mathcal{D}_{\mu} q = \partial_{\mu} q +qB_{\mu}.  
\end{equation}

Now we define the modified twisted de Rham connection 
\begin{equation}
    \nabla_{\mu, \epsilon} = \partial_{\mu}+ \partial_{\mu} \log \Phi_{\epsilon} \wedge, \label{eq: modifiedDRhamDiff}
\end{equation}
then $\nabla_{\mu,0}= \partial_{\mu}+\partial_{\mu}\log \Phi \wedge$ recovers the original twisted de Rham differential. We deonte $\Phi_{\epsilon}=\Phi G_{\epsilon}$, and denote $G_{\epsilon}=e^{R_{\epsilon}}$. Then we calculate
\begin{equation}
\begin{aligned}
    \nabla_{x,0} (G_{\epsilon} \omega) &=d_x(G_{\epsilon}\omega)+d_x \log \Phi \wedge G_{\epsilon}\omega \\
    &= G_{\epsilon} (  d_x \omega   +d_xR_\epsilon \wedge \omega +d_x \log  \Phi \wedge \omega    ) \\
    &= G_{\epsilon} (  d_x \omega + (d_x \log \Phi_{\epsilon})\wedge\omega) =G_{\epsilon} \nabla_{x,\epsilon} \omega. 
    \end{aligned}
\end{equation}
For any irregular time directions, we also have
\begin{equation}
    \nabla_{\mu,0}(G_{\epsilon}\omega) =G_{\epsilon}  \nabla_{\mu,\epsilon} \omega. \label{eq: parallel1}
\end{equation}
Now, since $\nabla_{x,0}$ contains no $\tau$, $\sum_{j\geq 0}\omega_j \tau^j$ is closed iff each $\omega_j$ is closed and is exact iff each $\omega_j$ is exact. Therefore we can choose the pre-image term by term. We then define
\begin{equation}
    B=R \otimes_{\mathbb{K}} \mathbb{K}^{\prime},\,\, \hat{C}_{\epsilon}^{\bullet} = (\Omega^{\bullet}_{B/\mathbb{K}^{\prime}}[[\tau]],\nabla_{x,\epsilon}),\,\,\hat{H}_{\epsilon}^l=H^l(\hat{C}_{\epsilon}^{\bullet}). 
\end{equation}
As a result, we conclude that
\begin{equation}
    H^l(\hat{C}_{\epsilon}^{\bullet}) \cong H^l(\Omega_B^{\bullet},\nabla_{x,0}) \hat{\otimes} \mathbb{K}^{\prime}[[\tau]]. \label{ea: iso1}
\end{equation}
Note that $H^l(\Omega_B^{\bullet},\nabla_{x,0})$ is exactly $M_{\rm GM}$. Hence, we write
\begin{equation}
    \hat{H}^l_{\epsilon} \cong  M_{\rm GM} \otimes_{\mathbb{K}} \mathbb{K}^{\prime}[[\tau]].
\end{equation}

The standard Schechtman-Varchenko logrithmic construction \cite{SchechtmanVarchenko} gives a $l$-form $\omega$ satisfying the KZ identity and the closed condition. $\omega$ can be expanded as 
\begin{equation}
    \omega = w(x;t) d^l x +\sum_I dt_I \wedge \eta_I + \text{terms with at least two $t$s}. \label{eq: SVform}
\end{equation}

We record why the form in (\ref{eq: SVform}) is defined over the completed localization used in (\ref{eq: expansion}). In the ordered-chain formula for the SV form, a pole at $x_b=z$ can occur only in a term whose word at the marked point ends in $f_b$. Its coefficient therefore vanishes for $b>1$, since $f_bv_{\omega_1}=0$ in $L(\omega_1)$.

Likewise, a pole at $x_a=x_b$ can occur only when the two labels are consecutive in the same chain. Exchanging them gives the same contracted chain on the diagonal with the opposite residue sign, so the paired residue is proportional to
$[f_a,f_b]$. It vanishes for $|a-b|>1$. This residue calculation applies to the total logarithmic form and hence also to its coefficients $\eta_I$ in (\ref{eq: SVform}).

The remaining moving-point denominators are of the form $x_b-u_{ai}$. Since $u_{ai}\in\tau K'[[\tau]]$, their inverses belong to $(R\otimes_K K')[[\tau]]$ by (\ref{eq: expansion}). Thus both the vertical form $w\,d^\ell x$ and the mixed
coefficients $\eta_I$ have the required formal expansions.

Now we compare the coefficients of $dt_I \wedge d^l x$, 
\begin{equation}
    (\partial_{t_I}+\partial_{t_I} \log(K_{\epsilon}\Phi_{\epsilon}))(wd^lx) -\frac{H_I}{\kappa}wd^lx=\nabla_{x,\epsilon}\eta_I. 
\end{equation}
Using (\ref{eq: modifiedDRhamDiff}), 
\begin{equation}
    \nabla_{t_I,\epsilon} (w\, d^lx)-B_{t_I}w \,d^lx =\nabla_{x,\epsilon} \eta_I. 
\end{equation}

Now, let $ q \in E_\epsilon^\vee$, we define the following morphism
\begin{equation}
    \mathcal{P}: q \mapsto [qw \,d^lx]. 
\end{equation}
Then
\begin{equation}
    \begin{aligned}
        \nabla_{\mu,\epsilon} \mathcal{P}(q)&= \nabla_{\mu,\epsilon}([qw\,d^lx]) = [\partial_{\mu} (qw\,d^lx)+\partial_{\mu} \log \Phi_{\epsilon} \wedge qw\,d^lx] \\
        &= [\partial_{\mu} qw d^lx +q(\nabla_{\mu,\epsilon}(w\,d^lx))] \\
        &= [\partial_{\mu} qw d^lx +q (\mathcal{B}_{\mu}w\,d^l x +\nabla_{x,\epsilon}\eta_{\mu})] \\
        &= [\partial_{\mu} qw d^lx +q\mathcal{B}_{\mu}w\,d^lx] \\
        &= [(\partial_{\mu}q+q\mathcal{B}_{\mu}) w\, d^lx]=[\mathcal{D}_{\mu}q \,w\,d^lx] \\
        &= \mathcal{P}(\mathcal{D}_{\mu} q).
    \end{aligned} \label{eq: parallel}
\end{equation}

Therefore we shown that the modified GM connection $\nabla_{\mu, \epsilon}$ intertwines with the dual KZ connection $\mathcal{D}_{\mu}$. 

\subsection{Surjectivity of $\mathcal{P}$}

We first consider the tensor component in which all $l$ lowering operators act on the factor $M_{\Lambda_0(\epsilon)}$ at the origin, while every other factor remains in its highest-weight. On this component, let $e^*$ extract the coefficient of
the ordered PBW monomial $f_1\cdots f_l v_0$, and extend $e^*$ by zero on the other tensor weight components. The contribution of this component to the SV weight function is
\begin{equation}
    W(x)=\sum_{\sigma \in S_l} \frac{f_{\sigma(1)}f_{\sigma(2)}\dots f_{\sigma(l)}}{(x_{\sigma(1)}-x_{\sigma(2)})\dots (x_{\sigma(l-1)}-x_{\sigma(l)})x_{\sigma(l)}}.
\end{equation}
We start with the $l=2$ case. Since $f_1f_2=f_2f_1+[f_1,f_2]$, while $e_*([f_1,f_2])=0$, hence $e_*(f_1f_2)=e_*(f_2f_1)=1$. In fact for general $l$, we have
\begin{equation}
    e_*(f_{\sigma(1)}\dots f_{\sigma(l)}) = e_*(f_{\sigma^{\prime}(1)    }\dots f_{\sigma^{\prime}(l)}) , \,\, \forall \sigma\in S_l.
\end{equation}
Therefore $e_*(W)=\sum_{\sigma\in S_l} 1/ (x_{\sigma(1)}-x_{\sigma(2)})\dots (x_{\sigma(l-1)}-x_{\sigma(l)})x_{\sigma_{l}}$. Using the Shuffle identity, 
\begin{equation}
    e_{*}(W)= \frac{1}{x_1 \dots x_l}.
\end{equation}
This yields the relation $\mathcal{P}(e_*)=(\prod_a y_a)d^lx$. 

Now let us consider the element $\rho_n = \prod_{a=1}^l (\mathcal{D}_{c_q^{(a)}})^{n_a}e_*$, $n_a \geq 0$. From the intertwining relation, we have
\begin{equation}
    \mathcal{P}(\rho_n) =\prod_a(\nabla_{c_1^{(a)},\epsilon})^{n_a}\mathcal{P}(e_*).
\end{equation}
The RHS can be computed directly. Since $\nabla_{c_1^{(a)},\epsilon}=\partial_{c_1^{(a)}}+\frac{y_a}{1+\epsilon S_a}$, $g(y):=\prod_a y_a$ does not depend on irregular times and $\partial_{c_1^{(a)}}S_a= y_a$, $\nabla_{c_1^{(a)},\epsilon}g= \frac{y_a}{1+\epsilon S_a}g$. It is clear that the action of $\nabla_{c_1^{(a)},\epsilon}$ will produce a factor $\frac{y_a}{1+\epsilon S_a}$ each time. Hence we can write 
\begin{equation}
    f_k = A_k(\epsilon) \frac{y_a^k}{(1+\epsilon S_a)^k}. 
\end{equation}
Induction then gives 
\begin{equation}
    A_k(\epsilon) =\prod_{j=0}^{k-1} (1-j\epsilon).
\end{equation}
Finally, 
\begin{equation}
    \mathcal{P}(\rho) =\left[ y^{n+1} \prod_{a=1}^l \frac{\prod_{j=0}^{n_a-1}(1-j\epsilon)}{(1+\epsilon S_a)^{n_a}}d^lx   \right] \label{eq: mapP}.
\end{equation}
Here $y^{n+1}=\prod_a y_a^{n_a+1}$.

There is one more problem: (\ref{eq: mapP}) gives $y^{n+1}$ instead of $y^n$, so We need to deal with this extra factor. Write $a_a^{\prime}=a_a-1$, then $\Phi_{a^{\prime}}=\Phi_a g$. Since $g$ is invertible on the open set, $\nabla_{x,a}(g\omega)=g\nabla_{x,a^{\prime}}\omega$. Recall $g$ does not depend on $z,c$, therefore this is an intertwining relation for all the parameters. This then gives an isomorphism
\begin{equation}
    M_{\rm GM}(a^{\prime}) \xrightarrow[\times g]{\sim} M_{\rm GM}(a)
\end{equation}
Since $\text{span}\{ [y^nd^lx]_{\Phi_{a^{\prime}}}  \} =M_{\rm GM}(a)$, we can multiply both sides by $g$ and
\begin{equation}
    \text{span} \{ [y^{n+1}d^lx]_{\Phi_a}  \} = M_{\text{GM}}(a). 
\end{equation}

Under the identification $\hat{H}_{\epsilon}^l \cong M_{\rm GM} (a)\otimes_{\mathbb{K}} \mathbb{K}^{\prime}[[\tau]]$, if we write this isomorphism by $\Theta_{\epsilon}$, then $\Theta_{\epsilon}(\mathcal{P}(\rho_{n_i}))$ can be written as 
\begin{equation}
    \Theta_{\epsilon} \mathcal{P}(\rho_{n_i})=\sum s_j\mathcal{C}_{ji}(\tau). \label{eq: Cid}
\end{equation}
Here $s_j$ is the $\tau\to 0$ limit of $\mathcal{P}(\rho_{n_i})$, hence $\mathcal{C}_{ji}(0)=\delta_{ji}$ and $C(\tau)=\text{Id}+O(\tau)$. This implies that $\mathcal{C}(\tau)$ is invertible in $\mathbb{K}^{\prime}[[\tau]]$. Therefore $\{\mathcal{P}(\rho_{n_i}), i=1,\dots,d\}$ already constitutes a basis of the cohomology. Moreover, each $\mathcal{P}(\rho_{n_i})$ is the image of a specific KZ row vector. The lifted classes form a basis over $\mathbb{K}^{\prime}[[\tau]]$. In particular, the period map is surjective after extension to $\mathbb{K}^{\prime}((\tau))$. 
\paragraph{The confluent KZ--GM correspondence.}
Finally, let $R=\mathbb{K}^{\prime}[[\tau]]$ and $F=\mathbb{K}^{\prime}((\tau))$. We denote the period map over $F$ by
$\mathcal{P}_{F}$ and define
\begin{equation}
    \mathcal{Q}_{\tau}
    = \frac{E_{\epsilon}^{\vee}\otimes F}{\ker\mathcal{P}_{F}}.
\end{equation}
Since $\mathcal{P}_{F}$ is surjective, it induces an isomorphism
\begin{equation}
    \overline{\mathcal{P}}_{\tau}\colon
    \mathcal{Q}_{\tau}\xrightarrow{\sim}\hat{H}_{\epsilon}^{l}[\tau^{-1}].
\end{equation}
By (\ref{eq: parallel}), the dual KZ connection preserves $\ker\mathcal{P}_{F}$ in the
$z$ and $c_{m}^{(a)}$ directions. Hence the connection descends to
$\mathcal{Q}_{\tau}$ and $\overline{\mathcal{P}}_{\tau}$ intertwines it
with the Gauss--Manin connection.

We then define the lattice
\begin{equation}
    \mathcal{L}_{\tau}
    = \overline{\mathcal{P}}_{\tau}^{-1}
    \bigl(\hat{H}_{\epsilon}^{l}\bigr).
\end{equation}
Since $C(0)=\mathrm{Id}$ in (\ref{eq: Cid}), $C(\tau)$ is invertible over $R$.
Therefore the classes of $\rho_{n_i}$, $i=1,\ldots,d$, form an $R$-basis
of $\mathcal{L}_{\tau}$. The Gauss--Manin connection preserves
$\hat{H}_{\epsilon}^{l}$ in the same parameter directions, so the induced
dual KZ connection preserves $\mathcal{L}_{\tau}$. Reducing modulo $\tau$
and using (\ref{ea: iso1}), we obtain an isomorphism of differential modules
\begin{equation}
    \mathcal{L}_{\tau}/\tau\mathcal{L}_{\tau}
    \cong \hat{H}_{\epsilon}^{l}/\tau\hat{H}_{\epsilon}^{l}
    \cong M_{GM}\otimes_{\mathbb{K}}\mathbb{K}^{\prime}. \label{eq: KZ-GMIsomorphism}
\end{equation}

\subsection{Description of the kernel} 
To be more precise, we give a more explicit description of $\ker\mathcal{P}_F$ in type $A_2$ for arbitrary irregular rank $r$. Let $T=\{0,u_{1i},u_{2i}\mid 1\leq i\leq r\}$ be the set of Verma insertion points and take $s=|T|=2r+1$. Write $x=x_1$, $y=x_2$, $u=x^{-1}$ and $v=y^{-1}$. For notation simplicity, we identify each insertion point with its index. 

Recall that we just took the full weight space $E_\epsilon$ in section $4$. At each insertion point, the two expressions $f_1f_2$ and $f_2f_1$ are linearly independent, while at $z$ only $f_2f_1$ survives in the corresponding weight space of $L(\omega_1)$. Thus a basis of $E_\epsilon^\vee$ can be chosen such that its components on the SV weight function are
\begin{align}
    W_{ij}w &=\frac{1}{(x-i)(y-j)}, \,i\in T\cup\{z\},\, j\in T,
    \\
    V_iw&=\frac{1}{(y-x)(x-i)}, \,i\in T\cup\{z\}.
\end{align}
Indeed, for $i\in T$, let $U_i,V_i$ extract the coefficients of $f_1f_2$ and $f_2f_1$ at the same insertion point, respectively. The shuffle identity gives $W_{ii}=U_i+V_i$, and for $i\neq j$, the two lowering operators act on distinct tensor factors. Consequently,
\begin{equation}
    \dim E_\epsilon=(s+1)^2=4(r+1)^2.
\end{equation}

The first family of elements in $\ker\mathcal{P}_F$ comes from the singular-vector conditions. Set $\lambda_i=-\frac{(\alpha_1,\Lambda_i)}{\kappa},\,\, \mu_i=-\frac{(\alpha_2,\Lambda_i)}{\kappa}$ and specifically $\lambda_z=\beta$ and $\mu_z=0$.
We also define
\begin{align}
    R_j&=\sum_{i\in T\cup\{z\}}\lambda_i W_{ij} +\beta(W_{jj}-V_j),\,j\in T,
    \\
    S_i&=\sum_{j\in T}\mu_j W_{ij}+\beta V_i, \,i\in T\cup\{z\}.
\end{align}
Then, by direct calculation,
\begin{align}
    (R_jw)\,dx\wedge dy &=\nabla_{x,\epsilon}\left(\frac{dy}{y-j}\right),
    \\
    (S_iw)\,dx\wedge dy &=-\nabla_{x,\epsilon}\left(\frac{dx}{x-i}\right),
\end{align}
which yields $R_j,S_i\in\ker\mathcal{P}_F$. Equivalently, these are the rows of the diagonal raising operators $e_1^{\rm tot}$ and $e_2^{\rm tot}$ multiplied by $-1/\kappa$. The coefficient matrix of these relations in the columns $W_{zj}$ and $V_i$ is block upper
triangular with diagonal entries $\beta$. Therefore these $2s+1$ relations are linearly independent and span $(\operatorname{Sing}E_\epsilon)^\perp$. Specifically, we have
\begin{equation}
    \dim\operatorname{Sing}E_\epsilon=s^2=(2r+1)^2.
\end{equation}

It remains to determine the relations among the $s^2$ components $W_{ij}$ with $i,j\in T$. For $a=1,2$, we choose an ordering $s_{a,0},\ldots,s_{a,s-1}$ of $T$ and start with
$0,u_{a1},\ldots,u_{ar}$. Then introduce the divided differences
\begin{equation}
    B_{pq}= \sum_{i=0}^{p}\sum_{j=0}^{q} \frac{W_{s_{1,i},s_{2,j}}}
    {\displaystyle \prod_{\substack{0\leq k\leq p\\k\neq i}} (s_{1,i}-s_{1,k})
    \prod_{\substack{0\leq l\leq q\\l\neq j}} (s_{2,j}-s_{2,l})},
    \,\, 0\leq p,q<s,
\end{equation}
an invertible triangular change of basis over $F$. By partial fraction decomposition,  $B_{pq}$ possesses the property
\begin{equation}
    \Theta_\epsilon\mathcal{P}_F(B_{pq}) = \left[
    \frac{G_\epsilon u^{p+1}v^{q+1}}
    { \prod_{i=0}^{p}(1-s_{1,i}u) \prod_{j=0}^{q}(1-s_{2,j}v)} \,d^2x \right]_{\Phi_a}.
    \label{eq: DividedDifferencePeriod}
\end{equation}
Recall that all $s_{a,i}\in\tau R$ and $G_\epsilon\equiv1\pmod{\tau}$, we have
\begin{equation}
    \Theta_\epsilon\mathcal{P}_F(B_{pq}) \equiv [u^{p+1}v^{q+1}d^2x]_{\Phi_a}
    \pmod{\tau}.
\end{equation}
Then it follows from the shifted basis constructed above that the classes of $B_{pq}$ for $0\leq p,q\leq r$ form another $R$-basis of $\mathcal{L}_\tau$.

To describe the remaining kernel explicitly, denote $I=\{0,\ldots,r\}^2,\,\, J=\{0,\ldots,s-1\}^2 \backslash I$, and $\operatorname{red}_{a'}$ the coefficientwise IBP reduction of Section~3 at the shifted parameters $a'_1=a_1-1$, $a'_2=a_2-1$, with respect to the monomial basis indexed by $I$. Let the coordinate
rows be
\begin{equation}
    H_{pq}=\operatorname{red}_{a'} \left( \frac{G_\epsilon u^pv^q}{\prod_{i=0}^{p}(1-s_{1,i}u) \prod_{j=0}^{q}(1-s_{2,j}v)} \right).
\end{equation}
Here each coefficient in $\tau$ requires only polynomial IBP reduction. Let $\mathsf M$ and $\mathsf N$ be the matrices formed by stacking the rows $H_{pq}$ indexed
by $I$ and $J$, respectively. Since $\mathsf M(0)=\mathrm{Id}$, the matrix $ \mathsf A=\mathsf N\mathsf M^{-1}$ is defined over $R$. In particular, its coefficients can be determined recursively by
\begin{equation}
    \mathsf A_0=\mathsf N_0,\,\, \mathsf A_m=\mathsf N_m- \sum_{k=0}^{m-1}\mathsf A_k\mathsf M_{m-k}, \,\, m\geq1,
\end{equation}
where the subscripts denote the coefficients of $\tau$.

Consequently, a basis of $\ker\mathcal{P}_F$ is given by
\begin{equation}
    \left\{R_j\right\}_{j\in T} \cup \left\{S_i\right\}_{i\in T\cup\{z\}}
    \cup \left\{ B_{pq}- \sum_{(k,l)\in I} \mathsf A_{(p,q),(k,l)}B_{kl}
    \right\}_{(p,q)\in J}.
    \label{eq: kernelBasis}
\end{equation}
Indeed, the last family belongs to the kernel by the IBP reduction above and is linearly independent since its coefficient block on $J$ is the identity. The remaining components indexed by $I$ have linearly independent images. This proves both independence and completeness of the displayed relations.

We mention that
\begin{equation}
    \dim_F\ker\mathcal{P}_F =\underbrace{4r+3}_{\text{singular-vector conditions}}
    +\underbrace{3r^2+2r}_{\text{additional relations}} =3(r+1)^2.
\end{equation}
For example, when $r=2$, the full weight space has dimension $36$, while its singular subspace has dimension $25$. The singular-vector conditions account for $11$ independent relations, and the remaining $16$ relations reduce the dimension to $9$, in agreement with the rank of the Gauss--Manin system.

\subsection{The general screening case}
In this section, we extend Sections~4.1--4.3 to the screening multiplicities $\mathbf N=(N_1,\ldots,N_\ell)$ of Section~3.4. Similarly, let $\ell=n-1$, $N=\sum_a N_a$, $y_{a,i}=x_{a,i}^{-1}$, and $\mathrm{vol}=\bigwedge_{a,i}dx_{a,i}$ in lexicographic order. Throughout this subsection we assume $r\geq\max_a N_a$ and keep the
genericity assumptions on the collision points. Then, let
\begin{equation}
  v=[\mathrm{vol}],\,\, M_{\mathrm{scr},\mathbf N}=L\cdot v \subseteq M_{\mathrm{GM},\mathbf N},
  \label{eq:multiScreened}
\end{equation}
where $L$ acts through the Gauss--Manin connection of the reduced density $\Phi_{\mathbf N}$ in $z$ and the irregular times. By the twisted exactness established in Section~3.4, $\mathcal D_{n,\mathbf N}v=0$. We will realize this cyclic module as the special fibre of a subquotient of the dual KZ system. We also emphasize that this argument requires no presentation of the full annihilator of $v$.

In the tensor product (\ref{eq: WtSp}), take the full weight space $E_{\epsilon,\mathbf N}$ of weight $\sum_I\Lambda_I-\sum_a N_a\alpha_a$, where the sum over $I$ includes the insertion at $z$. Keep the collision points $u_{aj}$ and take
\begin{equation}
  \Lambda_z=\omega_1,\,\, \Lambda_{aj}=-\frac{\kappa}{\epsilon}\omega_a,\,\,
  \Lambda_0=-\kappa\sum_{a=1}^{\ell} \left(a_a+1-\frac r\epsilon\right)\omega_a . 
  \label{eq:multi-kz-weights}
\end{equation}
The unit shift at the origin compensates for the factor contributed by the weight function below. We remove the exterior scalar $K_\epsilon$ computed with these shifted weights. By specifying $\beta=-1/\kappa$, the interaction exponent between two distinct screening variables of $a,b$ is $(\alpha_a,\alpha_b)/\kappa$. It equals $-2\beta$ for $a=b$, $\beta$ for $|a-b|=1$, and zero otherwise. Let
\begin{equation}
  S_a(y)=\sum_{m=1}^r\frac{c_m^{(a)}}m y^m,\, g=\prod_{a,i}y_{a,i},\,
  G_\epsilon=\prod_{a,i} (1+\epsilon S_a(y_{a,i}))^{1/\epsilon} e^{-S_a(y_{a,i})}
\end{equation}
as in section~4.2. Applying the factorization $\Phi_{\epsilon}=\Phi G_{\epsilon}$ separately to each variable gives the following identity of reduced densities, with consistent choices of branches,
\begin{equation}
  \Phi^{\mathrm{KZ}}_{\epsilon,\mathbf N} =g^{-1}G_\epsilon\Phi_{\mathbf N}.
  \label{eq:multi-density-shift}
\end{equation}

Write $\epsilon=\tau^r$, $\mathcal O=\mathbb K'[[\tau]]$ and $F=\mathbb K'((\tau))$. All parameter derivatives fix $\tau$. As in Section~4.2, we write $\omega_{\mathbf N} =w_{\mathbf N}\mathrm{vol} +\sum_I dt_I\wedge\eta_I+\cdots$, where the dots denote terms containing at least two differentials of the insertion points. In the presence of multiple screenings, we sum over all permutations of the screening variables associated with the same simple root. The pole analysis remains unchanged. Indeed, exchanging
two consecutive screening variables of the same simple root gives opposite residues along their diagonal, while the corresponding product of lowering operators
remains unchanged. Hence these residues cancel. Namely, the paired residue on a diagonal of nonadjacent labels/colors vanishes by $[f_a,f_b]=0$, and a pole at $x_{a,i}=z$ for $a>1$ is excluded by $f_a v_{\omega_1}=0$. The same-color diagonals are included in the screening divisor and the moving denominators are expanded formally using $u_{aj}\in\tau\mathcal O$.

Multiplication by $g^{-1}G_\epsilon$ identifies the completed twisted complex for \eqref{eq:multi-density-shift} with that for $\Phi_{\boldsymbol N}$ and intertwines the parameter connections. Thus, in the latter complex, the period map takes the form
\begin{equation}
  \mathcal{P}_F(q)=[g^{-1}G_\epsilon\,q w_{\mathbf N}\mathrm{vol}], \,\, \mathcal{P}_F:E_{\epsilon,\boldsymbol N}^{\vee}\otimes F \to M_{\mathrm{GM},\mathbf N}
    \otimes_{\mathbb K}F .
  \label{eq:multiPeriodMmap}
\end{equation}
As in Section~4.2, the Schechtman--Varchenko identity gives $\nabla_\mu \mathcal{P}_F(q)=\mathcal{P}_F(D_\mu q)$ for $\mu=z,c_m^{(a)}$, where $D_\mu q=\partial_\mu q+qB_\mu$ is the normalized dual pullback connection.

On the component with all lowering operators acting at the origin, let $e_{\mathbf N}^*$ extract the coefficient of the ordered PBW monomial $f_1^{N_1}\cdots f_\ell^{N_\ell}v_0$. We extend it by zero on the other tensor components. Since $f_af_b=f_bf_a+[f_a,f_b]$ and the commutator reduces the PBW degree by one, the coefficient of $f_1^{N_1}\cdots f_\ell^{N_\ell}v_0$ is independent of the ordering of the lowering operators. Hence every ordering of the labelled generators contributes the same coefficient. The shuffle identiy then gives
\begin{equation}
  e_{\mathbf N}^*w_{\mathbf N}=g,\,\, \mathcal{P}_F(e_{\boldsymbol N}^*)=[G_\epsilon\,\mathrm{vol}]
  \label{eq:multiImageA}
\end{equation}
by applying to all labels. Here we use the sum over labelled permutations and any overall symmetrization constant can be absorbed into $e_{\mathbf N}^*$.

Let $C_F$ be the smallest $F$-subspace containing $e_{\mathbf N}^*$ and stable under all $D_\mu$. We claim that
\begin{equation}
  \mathcal{P}_F(C_F)=M_{\mathrm{scr},\mathbf N}\otimes_{\mathbb K}F ,
  \label{eq:multiImageB}
\end{equation}
here $M_{\rm scr, \mathbf{N}}$ is defined in (\ref{eq:multiScreened}). For the first inclusion, let $A=\mathbb K[\mathbf y]$ and $G=\prod_a S_{N_a}$. By the Newton identities, $A^G$ is generated by $p_m^{(a)}=\sum_i y_{a,i}^m$ with $1\leq m\leq N_a$. For any parameter-independent polynomial $f$ we have
\begin{equation}
  m\nabla_{c_m^{(a)}}[f\,\mathrm{vol}] =[p_m^{(a)}f\,\mathrm{vol}],\,\, 1\leq m\leq r.
\end{equation}
Since $N_a\leq r$, iteration and $\mathbb K$-linearity show that $[f\,\mathrm{vol}]\in M_{\mathrm{scr},\mathbf N}$ for every $f\in A^G$. Now
\begin{equation}
  \log G_\epsilon =\sum_{a,i}\sum_{k\geq2} \frac{(-1)^{k+1}}{k}\epsilon^{k-1}S_a(y_{a,i})^k .
\end{equation}
Thus $G_\epsilon\in 1+\tau^r A^G[[\tau]]$. By (\ref{eq:multiImageA}), $\mathcal{P}_F(e_{\mathbf N}^*)$ belongs to $M_{\mathrm{scr},\mathbf N}\otimes_{\mathbb K}\mathcal O$ and reduces to $v$ modulo $\tau$. The first inclusion follows
from the intertwining relation.

Conversely, the finite dimensionality of twisted de Rham cohomology allows us to choose $\mathcal{P}_1,\ldots,\mathcal{P}_d\in L$ such that $s_j=\mathcal{P}_j(\nabla)v$ form a $\mathbb K$-basis of $M_{\mathrm{scr},\mathbf N}$. Set $\rho_j=\mathcal{P}_j(D)e_{\mathbf N}^*$. Since the parameter connections preserve the $\tau$-adic filtration on the target,
\begin{equation}
  \mathcal{P}_F(\rho_j)=\mathcal{P}_j(\nabla)[G_\epsilon\,\mathrm{vol}]
    \equiv s_j \pmod{\tau(M_{\mathrm{scr},\mathbf N} \otimes_{\mathbb K}\mathcal O)} .
\end{equation}
The change-of-basis matrix is therefore invertible over $\mathcal O$. This proves \eqref{eq:multiImageB} and shows that the $\mathcal{P}_F(\rho_j)$ form an $\mathcal O$-basis of $M_{\mathrm{scr},\mathbf N}\otimes_{\mathbb K}\mathcal O$.

The kernel of $P_F|_{C_F}$ is stable under every $D_\mu$. Let $\overline P_F$ denote the induced isomorphism from $C_F/\ker(P_F|_{C_F})$ onto the target in (\ref{eq:multiImageB}), and define
\begin{equation}
  \mathcal L_{\tau,\mathbf N}  =\overline P_F^{-1} \left(M_{\mathrm{scr},\mathbf N}
  \otimes_{\mathbb K}\mathcal O\right).
\end{equation}
The classes of the $\rho_j$ form a basis of this stable lattice, even though the row vectors themselves may have poles in $\tau$. Reduction gives an isomorphism of differential modules
\begin{equation}
  \mathcal L_{\tau,\mathbf N}/\tau\mathcal L_{\tau,\mathbf N} \simeq M_{\mathrm{scr},\mathbf N} \otimes_{\mathbb K}\mathbb K'.
  \label{eq:multiKZScreened}
\end{equation}
Under this isomorphism the class of $e_{\mathbf N}^*$ maps to $v$ and is therefore annihilated on the special fiber by $\mathcal D_{n,\boldsymbol N}$. The comparison concerns the cyclic screened sector and requires neither a rank formula nor
a proof that polynomial insertions generate the full twisted cohomology.

\subsection{Local Stokes data of the confluent correspondence}

An immediate consequence of the above correspondence is the compatibility of the local Stokes data on the two sides. Throughout this subsection, the KZ side refers to the reduced confluent dual KZ module at $\tau=0$ constructed in Section~4.3. The analytic confluence of the monodromy data of the regular KZ equations as $\tau\to 0$ is a separate problem and will not be addressed here.

In the one-screening-per-root sector, we fix generic irregular times $\mathbf{c}$ and consider the meromorphic connections in the $z$-direction near $z=0$.
By (\ref{eq: GMmoduleIsomorphism}) and (\ref{eq: KZ-GMIsomorphism}), we have an isomorphism of differential modules
\begin{equation}
    \mathcal{L}_\tau/\tau\mathcal{L}_\tau \simeq M_{\mathrm{GM}}\otimes_{\mathbb{K}}\mathbb{K}'
    \simeq (L/\mathcal{I})\otimes_{\mathbb{K}}\mathbb{K}'.
\end{equation}
Here $L/\mathcal{I}$ describes the screened BPZ sector, whose local solution space is contained in that of the scalar BPZ equation $\mathcal{D}_n\Psi=0$. After choosing a local branch of the algebraic extension $\mathbb{K}'$ and passing to a common finite ramification of the local coordinate $z$ if necessary, the above isomorphism induces an isomorphism of germs of meromorphic connections at the origin.

By the irregular Riemann--Hilbert correspondence \cite[Lecture~6, Theorem~2]{Sabbah:Chicago}, the corresponding Stokes-filtered local systems are therefore isomorphic. In particular, their exponential factors, formal monodromy and Stokes automorphisms are identified under the above isomorphism. With compatible choices of formal bases, the Stokes matrices satisfy
\begin{equation}
    S_\theta^{\mathrm{conf,red}} = S_\theta^{\mathrm{GM}} = S_\theta^{\mathrm{scr}},
\end{equation}
where $\theta$ denotes a Stokes direction. The shift of the screening exponents used in Section~4.3 does not affect this identification, since multiplication
by $g=\prod_{a=1}^{\ell}y_a$ intertwines the connections
in both the $z$ and the irregular-time directions.

Note that the above comparison is formulated for the reduced screening
period $\Psi$. Recall that the full conformal block is $\mathcal{B}_\Gamma=K(z,\mathbf{c})\Psi_\Gamma$, where $K$ is defined in (\ref{eq: Kexpression}).
This amounts to tensoring the reduced connection with a rank-one meromorphic connection. Consequently, each formal exponential factor $q_i$ is shifted to $q_i-\sum_{a,m}\frac{(n-a)c_m^{(a)}}{nmz^m} $, while all differences $q_i-q_j$ remain unchanged. In particular, the Stokes directions and Stokes matrices are preserved,
whereas the formal monodromy acquires a scalar factor,
\begin{equation}
    S_\theta^{\mathcal{B}}=S_\theta^{\mathrm{scr}}, \,\, M_{\mathrm{form}}^{\mathcal{B}}
    =e^{2\pi i(-\sum_{a=1}^{n-1}\frac{(n-a)a_a}{n})}M_{\mathrm{form}}^{\mathrm{scr}}.
\end{equation}

\paragraph{Dependence on the irregular times.}
The Euler relation implies
\begin{equation}
    z\partial_z\Psi = \left( \mu_0-\sum_{a=1}^{n-1}\sum_{m=1}^{r} mc_m^{(a)}\partial_{c_m^{(a)}}
    \right)\Psi.
\end{equation}
Thus, with compatible transport of the integration cycles, the screening periods satisfy the scaling relation
\begin{equation}
    \Psi\left(tz,\{t^mc_m^{(a)}\}\right)
    =t^{\mu_0}\Psi(z,\mathbf{c}).
\end{equation}
In particular, the asymptotic behavior near $z=0$ can be studied through the weighted scaling flow in the space of irregular times.

More generally, the flatness of the Gauss--Manin connection yields the compatibility equations for deformations in the irregular times. On parameter domains admitting a good
formal decomposition on which the pole orders of the differences of distinct exponential factors remain constant, these deformations are locally isomonodromic. In particular, the Stokes data are locally constant under compatible transport of the formal bases and Stokes sectors, although the Stokes directions themselves may vary with the irregular times.

\paragraph{The general Multi-Screening case. }
Although the completeness of the IBP relations is not specified yet for the multi-screening sectors, we can still establish a Stokes equivalence under the assumption $r\geq\max_a N_a$. Indeed, by (\ref{eq:multiKZScreened}), the reduced confluent dual KZ module is isomorphic to $M_{\mathrm{scr},\mathbf N}\otimes_{\mathbb K}\mathbb K'$.
Consequently, the corresponding Stokes-filtered local systems are isomorphic. This identification only requires the isomorphism of the screened differential modules,
without an explicit description of their annihilating ideals.

\section{Physical correspondence}
The screening density $\Phi$ played a central role in the preceding sections. Its periods solve the BPZ equation, and the same density arises from the collision limit of the KZ master function. We now give a gauge-theoretic interpretation of this construction. We first show how $\Phi$ emerges from the localization integral for a three-dimensional holomorphic block. We then discuss a possible four-dimensional interpretation of the KZ–Gauss–Manin correspondence in terms of surface defects.

\subsection{The 3d explanation}

In $3$d $\mathcal{N}=2$ supersymmetric gauge theory, we can study the protected partition function defined on $D^2 \times S^1$. Through the techniques of localization, the original path integral can be turned into finite dimensional integral of gauge holonomy \cite{Beem:2012mb}. For $U(1)$, there is only one holonomy variable, say $u$. Then a block has the form
\begin{equation}
    \mathcal{B}_{\mathfrak{q}}=  \int_{\Gamma} \frac{du}{u} Z_{\rm FI}(u)Z_{\rm matter}(u) . 
\end{equation}
Following \cite[Eqs.~(2.2)--(2.5)]{Aganagic:2013tta}, we consider a $U(1)$ gauge theory with vanishing Chern--Simons level and $r+1$ pairs of fundamental
and anti-fundamental chiral multiplets. The corresponding
block can be written as
\begin{equation}
    \mathcal{B}_{\mathfrak{q}}= \int_{\Gamma} \frac{du}{u} u^{-\eta} \prod_{a=0}^r  \frac{(\bar{\mu}_au; \mathfrak{q})_{\infty}}{(\mu_a u ; \mathfrak{q})_{\infty}}, \label{eq: 3dblock}
\end{equation}
where we uesed the $q$-Pochhammer symbol, namely $(v,\mathfrak{q})_{\infty}= \prod_{k=0}^{\infty}(1-v\mathfrak{q}^k)$. The infinite product can be thought as the contribution of infinite fluctuation modes under the equivariant background. In the conventions of \cite[Eq.~(2.3)]{Aganagic:2013tta}, a pair of fundamental/anti-fundamental chirals contributes exactly $Z_{\rm flavor}=   \frac{(\bar{\mu}_au; \mathfrak{q})_{\infty}}{(\mu_a u ; \mathfrak{q})_{\infty}}$, and (\ref{eq: 3dblock}) then corresponds to the contribution of $r+1$ pairs of such flavor multiplets. $u^{-\eta}$ can be thought as the Fayet-Iliopoulos term. 

Consider the expression $\mathcal{R}_{\mathfrak{q}}(v)= \frac{(\mathfrak{q}^{-\gamma}v;\mathfrak{q})_{\infty}}{(v;\mathfrak{q})_{\infty}}$. We calculate directly that
\begin{equation}
    \log \mathcal{R}_{\mathfrak{q}}(v) = \sum_{m=1}^{\infty} \frac{1-\mathfrak{q}^{-\gamma m }}{m(1-\mathfrak{q}^m)}v^m.
\end{equation}
Let $\mathfrak{q}=e^h$ and let $h\to 0 $, then $\frac{1-e^{-\gamma mh}}{1-e^{mh}} \to -\gamma$, and $\log \mathcal{R}_{\mathfrak{q}}(v) \to -\gamma \sum_{m=1}^{\infty}v^m/m = \gamma \log(1-v)$. Equivalently,
 \begin{equation}
     \mathcal{R}_{\mathfrak{q}}(v) \to (1-v)^{\gamma}, \,\,h\to 0. 
 \end{equation}

Through applying $\mu_0=z,\, \bar{\mu_0}= \mathfrak{q}^{-\beta}z, \, \mu_a= t_a, \,\bar{\mu}_a=\mathfrak{q}^{-\gamma_a} t_a$, the limit of block is
\begin{equation}
    \mathcal{B}_{\rm reg} = \int_{\Gamma} \frac{du}{u} u^{-\eta}(1-zu)^{\beta}\prod_{a=1}^r (1-t_a u )^{\gamma_a}. \label{eq: intgrand1}
\end{equation}
Since $\log \prod_{a=1}^r (1-t_a u )^{\gamma_a}= \sum \gamma_a \log (1-t_a u )=-\sum_{m=0}^{\infty} u^m/m (\sum_a \gamma_a t_a^m)$. If we define $M:=-\sum_a \gamma_a t_a^m$, then the last part of the integrand in (\ref{eq: intgrand1}) is exactly
\begin{equation}
    \exp \left(  \sum_{m=1}^{\infty} \frac{M_m}{m} u^m\right).
\end{equation}
 We further choose $t_a = \delta \xi_a$ and keep $M_m=c_m,\,\,m=1,2,\dots ,r$. In other words, we simultaneously let $\gamma_a$ diverge while keep the first $r$ masses fixed. Then for $m>r$, $M_m=O(\delta^{m-r}) \to 0$. Therefore finite irregular times are left, 
 \begin{equation}
     \mathcal{Z}= \int_{\Gamma}\frac{du}{u} u^{-\eta} (1-zu)^{\beta} e^{c_1u+c_2u^2/2+\dots c_ru^r/r}. 
 \end{equation}
 We make the replacement $x=1/u$, then since $du/u = -dx/x$ and $u^{-\eta}(1-zu)^{\beta}=x^{\eta-\beta}(x-z)^{\beta}$,
 \begin{equation}
     \frac{du}{u}u^{-\eta}(1-zu)^{\beta}= -dx x^{\eta-\beta-1} (x-z)^{\beta}. 
 \end{equation}
 If $\eta=\alpha+\beta+1$, then the above expression is precisely $-dx \,x^{\alpha}(x-z)^{\beta}$ and the exponential term is $\exp(\sum_{m=1}^rc_m/ (mx^m))$. This recovers (\ref{eq: mfunction}) when $l=1$. To recover the $\Phi$ for general $l$, we first explain that the factor $(x_a-x_{a+1})^{\beta}$ arises from the bifundamental. Indeed, in the CFT limit, we have $\mathcal{R}_{\mathfrak{q},\beta}(u_{a+1}/u_a)\to (1-u_{a+1}/u_a)^{\beta}=x_{a+1}^{-\beta} (x_{a+1}-x_a)^{\beta}$. From the first point to the marked point we obtain $(1-zu_1)^{\beta}= x_1^{-\beta}(x_1-z)^{\beta}$. If we let $\eta_a= a_a+\beta+1$, the power of $x_a$ is exactly $\eta_a-\beta-1=a_a$. On the other hand, each node has its own irregular times. We first send $h$ to $0$, i.e. $\mathfrak{q}\to 1$, then let $t_{as}=\delta \xi_{as}$ and $\delta\to 0$. We solve 
 \begin{equation}
     -\sum_{s=1}^r \gamma_{as}t_{as}^m = c_m^{(a)},\,t_{as}=\delta\xi_{as},\,1\leq m \leq r.
 \end{equation}
 at each node. This system is invertible if $\xi_{as}$s at each node $a$ are pairwisely distinct. Hence $\prod_{s=1}^r (1-t_{as}u_a)^{\gamma_{as}} \to \exp (\sum_{m=1}^r c_m^{(a)}/(mx_a^m ))$. 

 This gives us a physical explanation of the Ward identities of the GM system. The irregular time differential $\partial_{c_k}$ can be interpreted as the Wilson loop insertions. Indeed, applying $\partial_{c_k}$ is equivalent to insert $u^k$ in the integrand, for example
 \begin{equation}
     \partial_{c_2}\mathcal{Z} = \frac{1}{2}\langle u^2 \rangle_{\rm unnorm},\,\, \partial_{c_3} \mathcal{Z}=\frac{1}{3} \langle u^3 \rangle_{\rm unnorm},\,\, k\partial_{c_k }\mathcal{Z}= \langle u^k \rangle_{\rm unnorm}
 \end{equation}

We also note that the Ward identities can be obtained from the CFT limit of the $q$-Pochhammer shift identity
\begin{equation}
    (v;\mathfrak{q})_{\infty}
    =(1-v)(\mathfrak{q}v;\mathfrak{q})_{\infty}.
\end{equation}
Consider the operator $\mathcal{T}f(z):=f(\mathfrak{q}z)$ and let $\mathcal{K}(z,u)
=(\mathfrak{q}^{-\beta}zu;\mathfrak{q})_{\infty}/
(zu;\mathfrak{q})_{\infty}$.
A direct calculation gives
\begin{equation}
    \frac{\mathcal{K}(\mathfrak{q}z,u)}
    {\mathcal{K}(z,u)}
    =\frac{1-zu}{1-\mathfrak{q}^{-\beta}zu}.
\end{equation}
Let $\widehat{U}$ denote the insertion of $u$ in the integrand. Since the $z$ dependence of the integrand comes entirely from $\mathcal{K}(z,u)$, integrating
the above identity after clearing the denominators over a common contour for $z$ and $\mathfrak{q}z$ gives
\begin{equation}
    \left[(1-\mathfrak{q}^{-\beta}z\widehat{U})\mathcal{T}
    -(1-z\widehat{U})\right]
    \mathcal{B}_{\mathfrak{q}}=0.
\end{equation}
Writing $\mathfrak{q}=e^h$, we expand $\mathcal{T}=1+hz\partial_z+O(h^2)$ and
$\mathfrak{q}^{-\beta}=1-\beta h+O(h^2)$. Hence
\begin{equation}
\begin{aligned}
    &(1-\mathfrak{q}^{-\beta}z\widehat{U})\mathcal{T}
    -(1-z\widehat{U})\\
    &\qquad=hz\left[(1-z\widehat{U})\partial_z
    +\beta\widehat{U}\right]+O(h^2).
\end{aligned}
\end{equation}
Taking the CFT limit followed by the collision limit described above, the insertion of $u$ is identified with $p_1=\partial_{c_1}$. Therefore, we recover the Ward identity
\begin{equation}
    \left[(1-zp_1)\partial_z+\beta p_1\right]
    \mathcal{Z}=0.
\end{equation}

The logarithmic vector fields $V_j$ of Section~3.2 also admit a three-dimensional interpretation. Write the block measure as $\prod_{b=1}^{\ell}(du_b/u_b)\,\mathcal I_{\mathfrak q}(u)$, and let $\mathcal{T}_a$ denote the shift $u_a\mapsto\mathfrak q u_a$. Fix $0\leq j\leq\ell-1$, with $u_0=z^{-1}$. For each $a>j$, insert $u_a-u_j$ in the shift identity for the $a$th holonomy. For $j\geq1$, this insertion is the difference of the fundamental Wilson-loop characters at nodes $a$ and $j$. For $j=0$, the second term is the fixed marked-point parameter. On a contour
admitting these shifts, the invariance of the Haar measure gives
\begin{equation}
  0=\sum_{a=j+1}^{\ell}\int_\Gamma
     \prod_{b=1}^{\ell}\frac{du_b}{u_b}\,
     (\mathcal{T}_a-1)\bigl[(u_a-u_j)\mathcal I_{\mathfrak q}(u)\bigr].
\end{equation}
Similarly, we have $\mathcal{T}_a=1+h\,u_a\partial_{u_a}+O(h^2)$. Taking the coefficient of $h$ at fixed masses and then performing the mass collision, on
a contour compatible with these limits, gives
\begin{equation}
  0=\int_\Gamma d^\ell u\, \sum_{a=j+1}^{\ell} \partial_{u_a}\!\left[u_a(u_a-u_j)\,\Xi(u)\right].
\end{equation}
Thus the weighted holonomy shifts yield precisely $V_j=\sum_{a>j}u_a(u_a-u_j)\partial_{u_a}$, with $u_a=y_a$ in the notation of Section~3.2. The choice of insertion makes the shift tangent to the screening divisor: its coefficient vanishes
at the boundary $u_{j+1}=u_j$, and consecutive shifted variables have equal coefficients whenever they coincide. The resulting Ward identity is therefore the integration-by-parts relation generated by $V_j$.

\paragraph{The 1d-3d coupled system.} Here remains a problem: the $3$d system only sees the master function, while the weight function remains absent. The point is that the above three-dimensional description can also be extended to incorporate the rational weight functions. Indeed, we consider a one-dimensional $\mathcal N=2$ supersymmetric quantum mechanics supported on the $S^1$ at the origin of the vortex plane, coupled to the restriction of the three-dimensional vector multiplets.

For instance, we can introduce a chiral--Fermi pair with the same gauge weight $R$ and auxiliary flavor charges $0$ and $-1$ respectively. With vanishing $E$- and $J$-terms and a background Wilson factor $y$, its normalized index reads
\begin{equation}
    Z_R(y)=y\frac{1-R/y}{1-R}, \, Z_R(1)=1, \,
    \left.y\partial_y Z_R(y)\right|_{y=1}
    =\frac{1}{1-R}.
\end{equation}
Thus the undeformed block measure is preserved, while a flavor charge insertion produces a simple pole.

Writing $X_a=u_a^{-1}$, the choices $R=t_I/X_a$ and $R=X_{a-1}/X_a$, together with a Wilson factor $X_a^{-1}$,
give respectively
\begin{equation}
    \frac{1}{X_a-t_I},\, \frac{1}{X_a-X_{a-1}},
\end{equation}
which are precisely the elementary rational factors entering the Schechtman--Varchenko weight function in Section~4. To incorporate the representation-valued structure, one
may further introduce an auxiliary Chan--Paton space carrying the lowering operators. For example, in type $A_2$, define
\begin{equation}
    J_a(X)=\sum_I\frac{f_a^{(I)}}{X-t_I}, \,\, F_a=\sum_I f_a^{(I)}.
\end{equation}
With the external couplings acting by right multiplication and the adjacent-node coupling acting by the adjoint action, the resulting ordered insertion is
\begin{equation}
    \left( J_1(X_1)J_2(X_2) +\frac{[F_2,J_1(X_1)]}{X_2-X_1} \right)\mathbf v.
\end{equation}
In the CFT limit this reproduces the SV weight function with one screening of each simple root. A microscopic derivation of the auxiliary couplings
is left for future work.

\subsection{The $4$d explanation}

We first take $n=3, r=2$ as an example. We consider the $4$d $D_6(SU(3))$ theory and specify the following setting: the $6$d $A2$ theory compactified on a sphere with a rank $2$ irregular puncture at the origin and a full regular puncture at infinity \cite{Wang_2016}. At the origin, the Hitchin field has the form
\begin{equation}
    \varphi(w) = \left( \frac{T_2}{w^3} +\frac{T_1}{w^2}+\frac{T_0}{w}+\dots\right) dw.
\end{equation}

In the generalized AGT correspondence, the mass data of punctures corresponds to the external momentum of $2$d Toda theory and the Coulomb data corresponds to the internal momentum of the sewing channel. 

In the $A2$ Toda theory we insert three primary vertex operators at $0, +\delta,-\delta$ respectively with momentum $\lambda_0, \lambda_+, \lambda_-$. We fix three Cartan vector
$C_0, C_1,C_2$ and choose 
\begin{equation}
    \lambda_+= \frac{C_2}{2\delta^2}+\frac{C_1}{2\delta},\,\,\lambda_-=\frac{C_2}{2\delta^2}-\frac{C_1}{2\delta},\,\, \lambda_0= C_0-\frac{C_2}{\delta^2},
\end{equation}
which satisfy $\lambda_0+\lambda_++\lambda_-=C_0$, $\delta(\lambda_+-\lambda_-)=C_1$, $\delta^2(\lambda_++\lambda_-)= C_2$. We define the following function
\begin{equation}
\begin{aligned}
    \mathcal{G}_{\delta}(w) &= \frac{\lambda_0}{w}+\frac{\lambda_+}{w-\delta}+\frac{\lambda_-}{w+\delta}\\
    &= \frac{C_0}{w}+\frac{C_1}{w^2}+\frac{C_2}{w^3}+\frac{\delta^2C_1}{w^4}+\frac{\delta^2 C_2}{w^5}+\dots. 
\end{aligned} 
\end{equation}
Therefore on the compact set away from the origin, $\mathcal{G}_{\delta}(w) \to \mathcal{G}_{\rm irr} (w):= \frac{C_0}{w}+\frac{C_1}{w^2}+\frac{C_2}{w^3}$. 

We briefly explain the function $\mathcal{G}_{\delta}(w)$. At the AHS point, the Seiberg-Witten curve becomes the so-called $S$-curve. 
\begin{equation}
    S:\,\,\, \prod_{i=1}^{3} (p-W_i^{\prime}(w)) =0 ,\,\,\, W_i^{\prime}(w)= \sum_s \frac{r_{s,i}}{w-t_s},
\end{equation}
where $r_{s,i}$ is the residue of the $s$th puncture on the $i$th sheet. From the AGT correspondence, $r_{s,i}= b(h_i,\lambda_s)$, here $h_i$ is the $i$th weight of $\mathfrak{sl}(3)$. 

In the generalized AGT correspondence, a fundamental surface defect $\mathfrak{D}_3(z)$ corresponds to the insertion of a degenerate vertex operator $V_{-b\omega_1}$, here $\omega_1$ is the first fundamental weight. Let $S_a(x_a)=V_{b\alpha_a}(x_a)$ denote the screening along the $a$th root. Then the contraction of it with the other three vertex operators is
\begin{equation}
    \mathcal{K}_{a,\delta}(x_a):=x_a^{-b(\alpha_a,\lambda_0)}(x_a-\delta)^{-b(\alpha_a,\lambda_+)}(x_a+\delta)^{-b(\alpha_a,\lambda_-)}.
\end{equation}
Then 
\begin{equation}
    \log  \mathcal{K}_{a,\delta}(x_a) \to -b(\alpha_a,C_0) \log x_a+\frac{b(\alpha_a,C_1)}{x_a}+\frac{b(\alpha_a,C_2)}{2x_a^2}
\end{equation}
Therefore we the dictionary is $a_a= -b(\alpha_a,C_0), c^{(a)}_m=b(\alpha_a,C_m)$. The rest part comes from the contraction of $V_{-b \omega_1}$ and $S_{1,2}$. One can check directly that this recovers $\Phi$. 

For general $n$ and $r$, the corresponding four-dimensional bulk theory is identified with the $D_{nr}(SU(n))$ theory. To see this, recall that $D_p(SU(n))$ theories admit a class-$\mathcal S$ realization in terms of the six-dimensional $A_{n-1}(2,0)$ theory compactified on a sphere with one Type-I irregular puncture and one full regular puncture. In our setup, the irregular puncture is located at $w=0$, where the Hitchin field takes the form
\begin{equation}
    \varphi(w)= \left( \frac{T_r}{w^{r+1}} +\frac{T_{r-1}}{w^r} +\cdots+ \frac{T_0}{w}
+\cdots \right)dw,
\end{equation}
with $T_r$ regular semisimple. The order-$(r+1)$ pole characterizes a rank-$r$ irregular singularity.

To identify the associated Seiberg--Witten geometry, let $y$ denote the spectral coordinate and introduce $s=\frac{1}{w},X=wy$. The Seiberg--Witten differential becomes
\begin{equation}
    \lambda_{\mathrm{SW}}=y\,dw=-X\frac{ds}{s},
\end{equation}
while the spectral equation can be written as
\begin{equation}
    \det\left(X\mathbf 1_n-L(s)\right)=0, \,\, L(s)=T_0+T_1s+\cdots+T_rs^r.
\end{equation}

Let $t_1,\ldots,t_n$ be the eigenvalues of $T_r$. Assigning weights $r$ and $1$ to $X$ and $s$, respectively, the leading quasi-homogeneous part of the spectral curve is
given by
\begin{equation}
    \det(X\mathbf{1}_n-T_rs^r) =\prod_{i=1}^n(X-t_i s^r).
\end{equation}
Since the Seiberg--Witten differential has scaling dimension one, we have $[X]=1$ and $[s]=1/r$. Recall that for the Type-I $D_p(SU(n))$ theory, the corresponding scaling dimensions are $[X]=1$ and $[s]=n/p$. Hence we obtain $p=nr$. Together with the full regular puncture at $w=\infty$, this identifies the four-dimensional bulk theory as $D_{nr}(SU(n))$.

\subsection{Wilson insertions and a proposed surface-defect transition}
\label{sec:common-defect-transition}
\paragraph{Comparison of the two types of collision limit.}
Let us first compare the collision of the Toda vertex operators with that of the KZ system in Section~4. In the example of Section~5.2, we fix the positions $0,\pm\delta$ and vary the momenta to obtain the irregular times. For the pullback of the KZ connection, it is convenient to keep the weights constant at fixed $\epsilon$ and vary the positions. In fact, we can use the same regular family on both sides.

Recall that $\ell=n-1$ and $b^2=\beta=-1/\kappa$. At each finite insertion point $t_I$ of Section~4.1, we take the Toda momentum to be $\lambda_I=-b\Lambda_I(\epsilon)$. In particular, $\lambda_z=-b\omega_1$. Then
\begin{equation}
    -b(\alpha_a,\lambda_I)
    =-\frac{(\alpha_a,\Lambda_I)}{\kappa},\,\,
    -(\lambda_I,\lambda_J)
    =\frac{(\Lambda_I,\Lambda_J)}{\kappa}.
    \label{eq:common-exponents}
\end{equation}
The first equality gives the contraction of the $a$th screening with $V_{\lambda_I}(t_I)$, while the second gives the contraction between two external vertices. Since the screening-screening exponent is also $(\alpha_a,\alpha_b)/\kappa$, the regular
free-field integrand is precisely $K_\epsilon\Phi_\epsilon$, with the out-state fixed by charge neutrality and a common choice
of branches.

To see how the irregular vertex arises, write $S_a(y)=\sum_{m=1}^r c_m^{(a)}y^m/m$. The roots $u_{ai}$ of the collision polynomial in Section~4.1 satisfy
\begin{equation}
    \prod_{i=1}^r(1-u_{ai}y)=1+\epsilon S_a(y).
    \label{eq:common-root-product}
\end{equation}
Using $\lambda_0=-\sum_a(a_a-r/\epsilon)\omega_a/b$ and
$\lambda_{ai}=-\omega_a/(b\epsilon)$, we obtain
\begin{align}
    G_\epsilon(w)
    &:=\frac{\lambda_0}{w}+\sum_{a,i}\frac{\lambda_{ai}}{w-u_{ai}}
      =-\frac{1}{b}\sum_a\omega_a
      \left[\frac{a_a}{w}+
      \frac{1}{\epsilon}\partial_w\log\big(1+\epsilon S_a(1/w)\big)\right]
      \notag\\
    &\longrightarrow
      \frac{1}{b}\sum_a\omega_a
      \left[-\frac{a_a}{w}+\sum_{m=1}^r\frac{c_m^{(a)}}{w^{m+1}}\right].
    \label{eq:common-current}
\end{align}
For $n=3$ and $r=2$ this gives exactly $G_{\rm irr}(w)$ of
Section~5.2, with the same identification of $a_a$ and $c_m^{(a)}$.

We can also recover the external factor $K(z,\mathbf c)$ directly.
Let $K_{\rm coll}$ be the subproduct of $K_\epsilon$ over pairs
of points in $\{0\}\cup\{u_{ai}\}_{a,i}$. Putting $d_a=(\omega_1,\omega_a)=(n-a)/n$ and writing
the remaining differences as $z-t_I$, we have
\begin{align}
    \frac{K_\epsilon}{K_{\rm coll}}
    &=\prod_a z^{-d_a(a_a-r/\epsilon)}
      \prod_{a,i}(z-u_{ai})^{-d_a/\epsilon}\notag\\
    &=z^{-\sum_a d_a a_a}
      \prod_a\big(1+\epsilon S_a(1/z)\big)^{-d_a/\epsilon}
      \longrightarrow K(z,\mathbf c).
    \label{eq:common-prefactor}
\end{align}
Here the powers of $z$ proportional to $1/\epsilon$ cancel. Although $K_{\rm coll}$ can depend on the times, it is common to all screening cycles. In Section~4 the derivatives act on the reduced period with the entire $K_\epsilon$ removed. For the full Toda block the remaining factor is $K_\epsilon/K_{\rm coll}$.
\paragraph{Surface-defect transition.}
We now return to the $D_6(SU(3))$ example with one screening of each simple root. The vortex gauge group is $U(1)\times U(1)$. Write $X_a$ for the multiplicative Coulomb coordinates, with $X_a\to x_a$ in the CFT limit. To realize the above collision
with the determinants of Aganagic, Haouzi and Shakirov (AHS, \cite{Aganagic:2013tta,Aganagic:2014oia}),
we take
\begin{equation}
    \mathcal I=\{*,(1,1),(1,2),(2,1),(2,2)\},\,\,
    t_*=z,\quad t_{(a,i)}=u_{ai},\,\,
    \gamma_{a' *}=\beta\delta_{a' 1},\,\,
    \gamma_{a',(a,i)}=\frac{\delta_{aa'}}{\epsilon}.
    \label{eq:common-flavours}
\end{equation}
Here $a,a'=1,2$ label the two nodes. Choose $P(v)=(v;\mathfrak q)_\infty$, $t=\mathfrak q^{-\beta}$ and $d=1+\beta$. The matter part of the block measure is
\begin{equation}
    \frac{P(tX_2/X_1)}{P(X_2/X_1)}
    \prod_{a=1}^2\prod_{I\in\mathcal I}
    \frac{P(\mathfrak q^{-\gamma_{aI}}A_{aI}/X_a)}
         {P(A_{aI}/X_a)},\,\,
    A_{1I}=t_I\mathfrak q^{-\gamma_{2I}-3d/2},\,\,
    A_{2I}=t_I\mathfrak q^{-d/2}.
    \label{eq:common-vortex-measure}
\end{equation}
The FI and Haar factors are $\prod_a X_a^{-\tau_a}dX_a/X_a$, where $\tau_1=-a_1-1-2\beta$ and $\tau_2=-a_2-1$ for this orientation of the bifundamental.

Let us first take $\mathfrak q\to1$ at fixed $\epsilon$. The marked flavor and the bifundamental give $(1-z/x_1)^\beta$ and $(1-x_2/x_1)^\beta$, respectively. Their powers of $x_1$ account for the $2\beta$ in $\tau_1$. The remaining flavors at
node $a$ give
\begin{equation}
    \prod_{i=1}^2(1-u_{ai}y_a)^{1/\epsilon}
    =\big(1+\epsilon S_a(y_a)\big)^{1/\epsilon},
    \,\, y_a=1/x_a .
    \label{eq:common-cft-limit}
\end{equation}
Thus we obtain $\Phi_\epsilon\,d^2x$ already at finite $\epsilon$. In particular, varying $c_m^{(a)}$ moves the points $u_{ai}$ at fixed exponents, so the pullback of Section~4.2 applies. Indeed, $\partial_{c_m^{(a)}}\log\Phi_\epsilon
=y_a^m/[m(1+\epsilon S_a(y_a))]$. Taking $\epsilon\to0$ then gives $\Phi\,d^2x$.

Now fix an admissible Higgs vacuum, initially at generic masses. At the AHS specialization there is at most one row at each node. Denote its length by $k_a$ and the empty-partition value of $X_a$ by $X_{a,0}$. From the fixed-point values in AHS, Eq.~(5.3), we have
\begin{equation}
    X_a=X_{a,0}\mathfrak q^{k_a},\,\, Z_H(Q_1,Q_2)=\sum_{(k_1,k_2)\ {\rm allowed}}
    Q_1^{k_1}Q_2^{k_2}Z_{k_1,k_2}.
    \label{eq:common-higgs}
\end{equation}
Here $Q_a$ counts instantons at node $a$ and $Z_{k_1,k_2}$ includes the bifundamental contribution. We remove the classical and perturbative factors and set $Z_{0,0}=1$. A Wilson loop $W_{-p,-s}$ wrapping the circle inserts $X_1^{-p}X_2^{-s}$. Hence, using the same normalization on both sides, we find
\begin{equation}
    Z_H[W_{-p,-s}](Q_1,Q_2) =X_{1,0}^{-p}X_{2,0}^{-s}
     Z_H(\mathfrak q^{-p}Q_1,\mathfrak q^{-s}Q_2).
    \label{eq:common-wilson}
\end{equation}
This holds coefficient by coefficient, even when the allowed row lengths are correlated, and extends to the masses in (\ref{eq:common-flavours}) wherever the normalized block has a
regular limit.

The affine construction singles out the charges $p,s$ directly. Write $u=y_1$, $v=y_2$, then the PBW component with both screenings at the origin has weight function $1/(x_1x_2)=uv$. At finite $\epsilon$, applying the two first-time derivatives $i$ and $j$ times to the reduced period gives the insertion
\begin{equation}
    u^{i+1}v^{j+1}
    \frac{\prod_{k=0}^{i-1}(1-k\epsilon)
          \prod_{k=0}^{j-1}(1-k\epsilon)}
    {(1+\epsilon S_1(u))^i(1+\epsilon S_2(v))^j}.
    \label{eq:common-cyclic}
\end{equation}
The rational factor tends to one as $\epsilon\to0$. Thus on an admissible horizontal cycle $\Gamma$ we obtain
\begin{equation}
    F_{ij}^\Gamma
    =\partial_{c_1^{(1)}}^i\partial_{c_1^{(2)}}^j
      \int_\Gamma uv\,\Phi\,d^2x
    =\int_\Gamma u^{i+1}v^{j+1}\Phi\,d^2x,
    \qquad 0\leq i,j\leq2 .
    \label{eq:common-F}
\end{equation}
These are precisely the limiting insertions of the nine Wilson
loops with $p=i+1$ and $s=j+1$.

To extract the Toda block, let $J_{ij}^\Gamma=\int_\Gamma u^iv^j\Phi\,d^2x$ in the same index range. Arrange $J^\Gamma$ and $F^\Gamma$ as columns in lexicographic order.
The basis of Section~3 and the shift $a_a\mapsto a_a-1$ in Section~4 give two bases of the same Gauss--Manin system for generic parameters. Hence $F^\Gamma=CJ^\Gamma$, where $C$ is independent of $\Gamma$. Since $J_{00}^\Gamma=\Psi_\Gamma$, the full screened Toda block is
\begin{equation}
    \mathcal B_\Gamma(z,\mathbf c)  =K(z,\mathbf c)\,e_{00}^{\mathsf T}C^{-1}F^\Gamma.
    \label{eq:common-block}
\end{equation}
Here $e_{00}$ selects the first component. We calculate $C$ and its determinant in Appendix~\ref{app:period-matrix}.

We now propose a four-dimensional interpretation of \eqref{eq:common-block}. Recall from Section~5.2 that the underlying four-dimensional theory in the present example
is $D_6(SU(3))$. We consider two defect configurations in the same bulk theory,
\begin{equation}
    \begin{aligned}
        \mathcal T_{\rm KZ} &= D_6(SU(3))+\mathcal D_{\rm mon}
        +\mathcal D_{\rm fund}(z),\\
        \mathcal T_{\rm Toda} &= D_6(SU(3))+\mathcal D_{\rm fund}(z),
    \end{aligned}
    \label{eq:defectConfigurations}
\end{equation}
where $\mathcal D_{\rm mon}$ denotes a regular monodromy surface defect and $\mathcal D_{\rm fund}(z)$ denotes a canonical surface defect associated with the defining
representation of $\mathfrak{sl}_3$.

In the six-dimensional $A_2$ theory on $\mathbb C_{\epsilon_1}\times\mathbb C_{\epsilon_2}\times C$, these arise from a codimension-two defect supported on
$\mathbb C_{\epsilon_1}\times\{0\}\times C$ and a codimension-four defect supported on
$\{0\}\times\mathbb C_{\epsilon_2}\times\{z\}$, respectively. Upon compactification along $C$, they give rise to two intersecting surface defects in four dimensions.

Motivated by the regular correspondence between intersecting surface defects and affine KZ equations with a defining-representation insertion \cite{JeongLee2024}, we conjecture that \eqref{eq:common-block} realizes the transition from $\mathcal T_{\rm KZ}$ to $\mathcal T_{\rm Toda}$ by removing the monodromy surface defect while retaining the fundamental insertion at $z$.

The proposed surface-defect transition also admits a complementary interpretation in terms of the GL-twisted $\mathcal N=4$ gauge theory. Following the string duality
discussed in \cite{JeongLee2024}, the $\Omega$-deformed theory of class $\mathcal S$ is related to the GL-twisted theory on $\Sigma\times C$, where $\Sigma=\mathbb R_{\geq 0}\times\mathbb R_{\geq 0}$ and $C$ is the compactification curve. In this duality frame, the insertion of a regular monodromy surface defect replaces the deformed principal Nahm pole boundary condition by a deformed Dirichlet boundary condition. For the intersecting configuration, the fundamental canonical surface defect corresponds to a Wilson line in the defining representation supported on the Neumann boundary and localized at $z\in C$.

The two corners formed by the Neumann boundary with the Dirichlet and principal Nahm pole boundaries support, respectively, the affine Kac--Moody algebra and the
principal $\mathcal W$-algebra. The latter is obtained from the former by quantum Drinfeld--Sokolov reduction \cite{Frenkel:2018dej}.

This suggests interpreting the removal of the monodromy surface defect, while retaining the fundamental insertion, as a change from Dirichlet to principal Nahm pole boundary
conditions. From this perspective, the functional $e_{00}^{T}C^{-1}$ in (\ref{eq:common-block}) is a candidate for the corresponding boundary-changing matrix element in the
screening realization. Establishing this identification directly in the presence of the irregular singularity is left for future work.

\appendix

\section{Properties of the transformations $F_0$ and $R_\beta$}

We prove the identities of Section~3.1 by applying both transformations to the formal generating series $a(\xi)e^{sD}$. Recall that $t=\xi-z$, $D=q_0\partial_\xi$ and $q_0=1+\beta$. Write
\begin{equation}
    A=\sum_{L\geq 0}a_L(\xi)D^L,\,\, A'=\sum_{L\geq 0}a_L'(\xi)D^L.
\end{equation}
The coefficients $a_L$ and the function $f$ below are analytic near $\xi=z$ and have no explicit dependence on $z$ before evaluation. Products with functions on the right denote composition with multiplication operators. All identities in $s$ are formal.

For a Laurent series $b(t)=\sum_j b_j(z)t^j$, let $b_+(t)=\sum_{j\geq 0}b_j(z)t^j$.
Since $c_j=j!q_0^j$ at $\nu=0$, the definition of $F_0$ gives
\begin{equation}
\begin{aligned}
    F_0\bigl(b(t)e^{sD}\bigr)&=\sum_{L\geq 0}\frac{s^L}{L!}
      \sum_{j=0}^L\binom Lj(-q_0)^j j!\, \partial_z^{L-j}\circ b_j(z)\\
    &=e^{s\partial_z}\circ b_+(-q_0s).
\end{aligned}
\label{eq:appA-F0-series}
\end{equation}
The same formula holds coefficientwise for $b(t,s)$, with the nonnegative part taken in $t$ at each order in $s$.

Set $A_s=a(\xi)e^{sD}$. Applying \eqref{eq:appA-F0-series} to $b(t)=a(z+t)$ and using $e^{s\partial_z}\circ h(z)=h(z+s)e^{s\partial_z}$, we obtain
\begin{equation}
    F_0(A_s) =e^{s\partial_z}\circ a(z-q_0s) =a(z-\beta s)e^{s\partial_z} =R_\beta(A_s).
    \label{eq:appA-translation}
\end{equation}
The last equality follows by expanding both factors in $s$ and using the definition of $R_\beta$. Comparing coefficients of $s^L/L!$ proves $F_0(A)=R_\beta(A)$ by linearity.

Since $\partial_s A_s=A_sD$, differentiating (\ref{eq:appA-translation}) gives
\begin{equation}
    F_0(A_sD) =R_\beta(A_s)\partial_z-\beta R_\beta(A_s'), \,\, A_s'=a'(\xi)e^{sD}.
\end{equation}
Similarly, $e^{sD}\circ f(\xi)=f(\xi+q_0s)e^{sD}$, so
\begin{equation}
    F_0(A_s\circ f) =a(z-\beta s)f(z+s)e^{s\partial_z} =R_\beta(A_s)\circ f(z).
\end{equation}
Taking coefficients proves the first two composition identities. Here $A_s\circ t^{-1}=b(t,s)e^{sD}$, where
\begin{equation}
    b(t,s)=\frac{a(z+t)}{t+q_0s},\,\, \frac{1}{t+q_0s}=\sum_{k\geq 0}(-q_0s)^k t^{-k-1}.
\end{equation}
To apply \eqref{eq:appA-F0-series}, we must first take the nonnegative part in $t$. Split
\begin{equation}
    b(t,s)= \frac{a(z+t)-a(z-q_0s)}{t+q_0s} +\frac{a(z-q_0s)}{t+q_0s}.
\end{equation}
The first term is a power series in $t$ and $s$, since its numerator is divisible by $t+q_0s$. The second contains only negative powers of $t$ in the expansion above. Thus the first term is precisely $b_+(t,s)$, and its value at $t=-q_0s$ is $a'(z-q_0s)$.
It follows that
\begin{equation}
    F_0(A_s\circ t^{-1}) =e^{s\partial_z}\circ a'(z-q_0s) =R_\beta(A_s').
\end{equation}
Comparing coefficients gives $F_0(A\circ t^{-1})=R_\beta(A')$. In particular, the two terms involving $R_\beta(A')$ cancel in the combination used in the Miura factorization,
\begin{equation}
    F_0\bigl(A\circ(D+f+\beta/t)\bigr) =R_\beta(A)\circ\bigl(\partial_z+f(z)\bigr).
\end{equation}

\section{The nine-dimensional period matrix}
\label{app:period-matrix}

In this appendix we calculate the matrix $C$ relating the two sets of
periods in Section~\ref{sec:common-defect-transition}. For $n=3$ and $r=2$, we suppress
$\Gamma$ and write
\begin{equation}
    u=x_1^{-1},\quad v=x_2^{-1},\quad h=z^{-1},\quad A=c_2^{(1)},\quad B=c_2^{(2)},\quad
    \mu_0=a_1+a_2+2\beta+2,\quad \mu_1=a_2+\beta+1 .
\end{equation}
For any polynomial $f$ let $\langle f\rangle=\int_\Gamma f\Phi\,d^2x$. Thus $J_{ij}=\langle u^iv^j\rangle$ and $F_{ij}=\langle u^{i+1}v^{j+1}\rangle$. Both columns are ordered as $(00,01,02,10,11,12,20,21,22)$.

\subsection{Reduction by the IBP relations}

Recall that $\langle T_s(f)\rangle=0$ for $s=0,1$, where
\begin{align}
    T_0(f)&=u(u-h)\partial_u f+v(v-h)\partial_v f+G_0f,\notag\\
    T_1(f)&=v(v-u)\partial_v f+G_1f,
    \label{eq:pm-T}\\
    G_0&=u(u-h)(c_1^{(1)}+Au)+v(v-h)(c_1^{(2)}+Bv)
            -a_1u-a_2v+\mu_0 h,\notag\\
    G_1&=v(v-u)(c_1^{(2)}+Bv)-a_2v+\mu_1u.\notag
\end{align}
For example, $\langle T_1(1)\rangle=0$ gives
\begin{equation}
    B\langle v^3\rangle
    =B J_{12}-c_1^{(2)}(J_{02}-J_{11})+a_2J_{01}-\mu_1J_{10}.
\end{equation}
The largest monomial we need is $u^3v^3$ in $F_{22}$. It therefore suffices to keep all $28$ monomials of total degree at most six. Order them as $u^iv^{k-i}$, first by $k=0,\ldots,6$ and then by $i=0,\ldots,k$. Let $\mathbf m$ be the resulting column and $m(f)$ the coefficient row such that $f=m(f)\mathbf m$.

As the $T_s$ raise the degree by at most three, we apply them to the ten monomials of degree at most three. There is one redundancy among the resulting twenty rows. Indeed, $[T_0,T_1]=(u-h)T_1$ gives
\begin{equation}
    T_0(G_1)-T_1(G_0+u-h)=0 .
\end{equation}
The coefficient of $T_1(u^3)$ in this relation is $-A$. We omit this row and denote by $R$ the $19\times28$ matrix with rows
\begin{equation}
    m\big(T_s(u^iv^{k-i})\big),\qquad
    s=0,1,\quad 0\leq k\leq3,\quad 0\leq i\leq k,\quad
    (s,k,i)\neq(1,3,3),
    \label{eq:pm-relations}
\end{equation}
in lexicographic order of $(s,k,i)$. The nonzero determinant below also shows that the remaining rows are independent.

For $g=1,uv$, define the $28\times28$ matrix $M(g)$ and the projection $\Pi$ by
\begin{equation}
    M(g)=
    \begin{pmatrix}
        \big(m(gu^iv^j)\big)_{0\leq i,j\leq2}\\ R
    \end{pmatrix},
    \qquad \Pi=(\mathbf 1_9\ \ 0_{9\times19}).
    \label{eq:pm-M}
\end{equation}
The first nine rows have the same order as $J$. Integrating gives
\begin{equation}
    M(1)\langle\mathbf m\rangle=\Pi^{\mathsf T}J,\qquad
    M(uv)\langle\mathbf m\rangle=\Pi^{\mathsf T}F .
\end{equation}
Eliminating $\langle\mathbf m\rangle$, we obtain
\begin{equation}
    C=\Pi M(uv)M(1)^{-1}\Pi^{\mathsf T},\,\,
    C^{-1}=\Pi M(1)M(uv)^{-1}\Pi^{\mathsf T}.
    \label{eq:pm-C}
\end{equation}
For example, the four overlapping monomials give $F_{00}=J_{11}$, $F_{01}=J_{12}$, $F_{10}=J_{21}$ and $F_{11}=J_{22}$. The last nineteen rows of $M(uv)M(1)^{-1}$ are $(0\ \mathbf 1_{19})$, since $M(uv)$ and $M(1)$ have the same last nineteen rows. Thus
\begin{equation}
    \det C=\frac{\det M(uv)}{\det M(1)}.
    \label{eq:pm-ratio}
\end{equation}

\subsection{Calculation of the determinant}

For both matrices we first expand along the first nine rows. This amounts to deleting the columns of $R$ corresponding to the monomials $gu^iv^j$, $0\leq i,j\leq2$. With the above ordering the sign of this expansion is positive in both cases.

For $g=1$, group the remaining rows by the degree $k$ of the input monomial, keeping $T_0$ before $T_1$ within each group. The sign of this row permutation is $-1$. The resulting matrix is block lower triangular. Its diagonal blocks only involve the terms of degree $k+3$, which are obtained by multiplying the input monomials by
\begin{equation}
    Au^3+Bv^3,\qquad B(v^3-uv^2),
\end{equation}
respectively. For example, the first block, with columns $v^3,u^3$, is $\left(\begin{smallmatrix}B&A\\B&0\end{smallmatrix}\right)$. The four blocks give
\begin{equation}
\begin{array}{c|cccc}
    k & 0 & 1 & 2 & 3\\ \hline
    \text{size} & 2 & 4 & 6 & 7\\
    \text{determinant} & -AB & A^2B^2 & -A^2B^3(A+B) & A^3B^3(A+B)
\end{array}
\end{equation}
and hence
\begin{equation}
    \det M(1)=-A^8B^9(A+B)^2 .
    \label{eq:pm-den}
\end{equation}

For $g=uv$, the columns left after the expansion correspond to $1,u,\ldots,u^6,v,\ldots,v^6$ and the six mixed monomials
\begin{equation}
    \mathcal U=(uv^4,u^4v,uv^5,u^2v^4,u^4v^2,u^5v).
\end{equation}
The six rows obtained by applying $T_0,T_1$ to $uv,uv^2,u^2v$ have support only in $\mathcal U$. After expanding along these rows, the constant column has only one entry, $\mu_0 h$ from $T_0(1)$. The columns $u^4,u^5,u^6$ can then only come from $T_0(u^k)$,
$k=1,2,3$. This leaves $T_1(1),T_1(u),T_1(u^2)$ for the columns $u,u^2,u^3$. The successive expansions are summarized below. Within each row group we use the displayed order, with $T_0$ before
$T_1$ in the first group.
\begin{equation}
\begin{array}{c|c|c}
    \text{rows} & \text{columns} & \text{determinant}\\ \hline
    T_s(uv),T_s(uv^2),T_s(u^2v),\ s=0,1 & \mathcal U & -A^3B^3\\
    T_0(1) & 1 & h\mu_0\\
    T_0(u),T_0(u^2),T_0(u^3) & u^4,u^5,u^6 & A^3\\
    T_1(1),T_1(u),T_1(u^2) & u,u^2,u^3 & \mu_1^3
\end{array}
\label{eq:pm-pivots}
\end{equation}
With the six remaining rows ordered as $T_0(v^k)$ followed by $T_1(v^k)$, $k=1,2,3$, and columns $v,\ldots,v^6$, the combined sign of the row and column permutations is $-1$.

To calculate this last block, denote by $L_k$ and $N_k$ the restrictions of $T_0(v^k)$ and $T_1(v^k)$ to the pure powers of $v$. From (\ref{eq:pm-T}) we obtain
\begin{align}
    N_k&=(k-a_2)v^{k+1}+c_1^{(2)}v^{k+2}+Bv^{k+3},\notag\\
    L_k-N_k&=h\big((\mu_0-k)v^k-c_1^{(2)}v^{k+1}-Bv^{k+2}\big).
\end{align}
Replace $L_1$ by $L_1-N_1$ and, for $k=2,3$, replace $L_k$ by
\begin{equation}
    L_k-N_k+hN_{k-1}=h(a_1+2\beta+1)v^k.
\end{equation}
The first three pivots are $h(\mu_0-1)$, $h(a_1+2\beta+1)$ and $h(a_1+2\beta+1)$. The last three rows restricted to $v^4,v^5,v^6$ are triangular with diagonal entries $B$. Combining these factors with (\ref{eq:pm-pivots}) yields
\begin{equation}
    \det M(uv)=A^6B^6h^4\mu_0(\mu_0-1) (a_1+2\beta+1)^2\mu_1^3 .
    \label{eq:pm-num}
\end{equation}
In particular, the first times drop out of both determinants. Substituting into (\ref{eq:pm-ratio}), we finally obtain
\begin{equation}
 \displaystyle
    \det C=-\frac{h^4(a_1+2\beta+1)^2(a_2+\beta+1)^3 (a_1+a_2+2\beta+1)(a_1+a_2+2\beta+2)} {A^2B^3(A+B)^2}.
    \label{eq:pm-det}
\end{equation}
Thus, for $AB(A+B)\neq0$ and $z\neq0$ finite, $C$ is invertible whenever the four linear factors in the numerator are nonzero. For the scalar block in (\ref{eq:common-block}) we need only the first row of $C^{-1}$. Equivalently, we can solve
$M(uv)^{\mathsf T}\xi=m(1)^{\mathsf T}$ and take $\mathcal B_\Gamma=K(z,\mathbf c)(\Pi\xi)^{\mathsf T}F^\Gamma$.

Finally, write $\partial_\mu J=A_\mu J$ and $\partial_\mu F=B_\mu F$ for the two Gauss--Manin systems. Applying $\partial_\mu$ to the change of basis $F=CJ$ gives
\begin{equation}
    \partial_\mu C=B_\mu C-CA_\mu,\,\, \mu=z,c_1^{(1)},c_1^{(2)},c_2^{(1)},c_2^{(2)}.
    \label{eq:pm-connection}
\end{equation}
Here $B_\mu$ can also be calculated from the IBP relations with $a_1,a_2$ replaced by $a_1-1,a_2-1$, since $uv\,\Phi_{\mathbf a}=\Phi_{\mathbf a-\mathbf 1}$.

\acknowledgments

I would like to thank Xiaomeng Xu for bringing to my attention the integral representations of the KZ and confluent KZ equations by Schechtman and Varchenko as well as the logarithmic differential forms underlying the Schechtman--Varchenko construction. I am also grateful to Babak Haghighat for useful physical insights and the talk ''Quantum Flat Connections, KZ Equations, and Integrability'' at RTISART-26 which provided both inspiration and direction for this work. I would also like to thank Zikang Wang for sharing helpful insights into the extension of the correspondence to the
multiple-screening case. Finally, I also acknowledge the use of ChatGPT in identifying and exploring the application of the twisted logarithmic comparison theorem of Bath and Saito to the treatment of higher-order poles in Section~3.




\bibliographystyle{unsrtnat}
\bibliography{biblio}

\end{document}